# Reflection-Constrained Coherent-State Control for Prescribed Signal Allocation in Multiport Wave-Chaotic Environments

Sooyoung Oh, *Member, IEEE*, Sun K. Hong, *Senior Member, IEEE*

***Abstract*— This work presents a reflection-constrained coherent-state control framework for prescribed signal allocation in a fixed multiport wave-chaotic environment. The relative amplitude and phase of two coherent inputs are optimized to satisfy constraints on input-side reflection and output-power-allocation accuracy while maximizing the delivered output power. A Pareto formulation is additionally used to characterize the trade-off between reflection suppression and useful output delivery. The framework is validated through full-wave simulation and experimentally demonstrated in a four-port wave-chaotic cavity for one-port-dominant and equal-power allocation. In the one-port-dominant measurement case, more than 99% of the delivered output power is directed to the selected port, whereas the equal-power case yields measured output fractions of approximately 0.505 and 0.495 with a reflected fraction below $10^{-2}$. A 16-QAM evaluation using the measured complex output responses further confirms that the prescribed power allocation translates into corresponding differences in signal recoverability. The results demonstrate joint control of reflection and fractional output-power distribution through the coherent input state together with selection among available cavity configurations, without requiring a massively programmable boundary.**

## I. INTRODUCTION

CONTROLLING electromagnetic energy flow in complex multiport environments is inherently challenging because reverberation and modal overlap establish strongly coupled propagation pathways among the accessible ports. Under such conditions, an excitation intended to enhance transmission toward selected outputs generally also produces backscattering toward the driven ports and redistributes power among unintended channels [1]-[5]. Yet, the same multipath interference that complicates wave transport also provides a rich degree of controllability when the incident fields or scattering response are deliberately manipulated [6]-[8]. This dual nature of complex scattering has motivated coherent-wave approaches that exploit interference not only to enhance transmission but also to suppress unwanted scattering and shape the redistribution of energy among multiple ports. Accordingly, the simultaneous control of input-side scattering and output-side energy distribution constitutes a central problem in coherent multiport wave manipulation.

A natural starting point for addressing this broader problem is the coherent suppression of outgoing scattering itself. Coherent perfect absorption (CPA) provides a prominent example, in which an appropriately tailored incident wavefront drives a lossy scattering system into a state with vanishing outgoing waves through destructive interference [9]-[14]. In scattering-matrix terms, this condition corresponds to a zero of the full scattering matrix at a real frequency, so that the incident energy is trapped and dissipated rather than delivered through distinct output channels. In our previous CPA-based wireless power transfer study [14], port-selective absorption in a complex cavity was achieved by breaking the degeneracy among competing loss channels using rectifiers with distinct operating bands, so that the carrier frequency determined which port became the dominant absorber. By contrast, the present work targets prescribed fractional allocation among output ports that share a common operating band, imposed through the coherent input state rather than through frequency-selective receiver hardware.

For multiport wave transfer, a more general framework is provided by reflectionless scattering modes (RSMs) [15]-[18]. Rather than requiring all outgoing channels to vanish, RSM theory partitions the accessible channels into a selected set of inputs and a complementary set of outputs, and seeks coherent incident states for which reflection back into the chosen input channels is suppressed while energy may still emerge through the remaining channels. The associated reflection zeros generally occur at complex frequencies, and when such a zero lies on the real-frequency axis, the corresponding steady-state solution is termed an RSM. In this sense, CPA can be regarded as a special limiting case of the broader RSM framework, whereas RSMs naturally accommodate reflectionless transmission and signal routing in multiport scattering systems.

Beyond their theoretical formulation, RSMs have progressively evolved into a practical framework for controlling wave

This work was supported by the National Research Foundation (NRF) of Korea [Grant NRF-2023R1A2C1007983]; and Institute of Information & communications Technology Planning & Evaluation (IITP) grant funded by the Korea government (MSIT) (RS-2024-00393808). (Corresponding author: Sun K. Hong.)

Sooyoung Oh and Sun K. Hong are with the School of Electronic Engineering, Soongsil University, Seoul, 06978, South Korea (e-mail: callme987@soongsil.ac.kr, shong215@ssu.ac.kr).

Sun K. Hong is also with the Department of Intelligent Semiconductors (DIS), Soongsil University, Seoul 06978, South Korea.

transport in complex scattering systems. Sol *et al*. demonstrated that RSMs could be functionalized for reflectionless programmable signal routing in a strongly reverberant microwave cavity [19]. By massively parametrizing the cavity boundary with a 304-element programmable metasurface, they tailored the scattering environment to simultaneously suppress reflection at the driven ports, suppress undesired transmission, and enhance transmission toward selected output ports. This approach enabled reconfigurable routing functionalities, including wavelength demultiplexing at multiple operating frequencies, as well as multichannel excitation in which an adapted coherent input wavefront was required to realize the desired reflectionless state. Programmable metasurfaces have likewise been employed to estimate and control reverberant wave fields in such complex cavities [13].

RSM-based coherent control was subsequently extended to highly multimodal photonic systems by Jiang *et al*., who experimentally demonstrated chaotic RSMs in a silicon stadium microcavity supporting more than a thousand overlapping optical modes [20]. Rather than reconfiguring the cavity itself, they accessed different RSMs by tuning the relative phase between two coherent optical excitations and further observed degeneracies between reflectionless states in the telecommunication wavelength band. The resulting control over the collective interference of chaotic modes was exploited to dynamically reshape the far-field radiation pattern of the microcavity, illustrating that RSMs can serve not only as reflection-suppressed states but also as a means of manipulating radiation from complex photonic systems.

More recently, Faul *et al*. extended this paradigm toward low-loss and broadband microwave functionality using a quasi-two-dimensional chaotic cavity backed by a mechanically programmable all-metallic metasurface [21]. By optimizing the metasurface configuration, they demonstrated low-loss reconfigurable reflectionless routing over an ultrawide frequency range, investigated the trade-off between routing fidelity and operational bandwidth, and further generalized the same programmable scattering platform to agile multiband filtering with reconfigurable pass- and stop-band characteristics. These developments show that RSMs have progressed from a theoretical reflectionless-scattering concept to a versatile basis for programmable routing, radiation control, and filtering across microwave and optical platforms.

Despite these advances, the RSM condition itself primarily specifies the suppression of scattering back into a selected set of input channels and does not uniquely prescribe how the remaining energy should be distributed among the complementary outputs. Indeed, when multiple output channels are available, additional constraints are generally required to realize a particular routing functionality beyond the reflectionless condition alone. In particular, satisfying the RSM condition does not by itself ensure a prescribed fractional power distribution among multiple discrete output ports. Moreover, low input-side reflection does not necessarily imply high useful output power, since part of the incident power may be dissipated within the scattering system. Reflection suppression, prescribed output-power allocation, and useful output delivery therefore impose distinct requirements that must be considered jointly. This motivates the selection of cavity configurations and coherent input states, together with the operating frequency when it is adjustable, to satisfy prescribed allocation and reflection constraints while maximizing the useful output power.

To address this problem, we develop a reflection-constrained coherent-input control framework for prescribed multiport signal allocation in complex scattering environments. The cavity configuration, operating frequency, and relative amplitude and phase of two coherent inputs are incorporated as control variables. For a specified output-power ratio, the control problem is formulated to maximize the total power delivered to the designated output ports subject to explicit constraints on input-side reflection and allocation accuracy. Here, the prescribed allocation is quantified through the fractional output-power distribution among the designated outputs. Two operating conditions are considered within this framework. In the first, frequency selection is available together with cavity-configuration and coherent-input control. In the second, the operating frequency is prescribed, and the allocation is sought through cavity-configuration and coherent-input selection without frequency adjustment.

Related work has demonstrated tunable power splitting based on scattering singularities in complex non-Hermitian systems [5]. Under the robust-splitting conditions, the relative amplitudes and phases of the outgoing waves are determined by the scattering response and remain insensitive to changes in the relative amplitude and phase of the incident waves, provided that the output does not vanish. The resulting splitting ratio can be adjusted by tuning the system parameters, whereas the total outgoing power still depends on the incident state and dissipation. In the two-port formulation considered in [5], the same ports serve as both inputs and outputs. This arrangement establishes robust splitting of the outgoing waves, with a different port partition and control objective from prescribed delivery to output ports that are separate from the driven ports.

The three-port platform in [21] uses a single driven port for its routing demonstrations. Although the same platform also supports RSMs under coherent excitation of two input ports, that partition leaves only one complementary output port. The present work addresses prescribed fractional allocation between two designated output ports that are distinct from the two coherently driven input ports. The relative input amplitude and phase are optimized to shape the interference governing both input-side reflection and output-power distribution. This formulation accommodates selective delivery and prescribed power sharing within the same optimization framework, with output fractions serving as explicit design targets. By separating the reflection and allocation constraints from the delivered-power objective, it allows acceptable reflection and distribution errors to be specified while seeking the highest useful output power among the considered feasible candidates. A separate Pareto analysis further characterizes the trade-off between reflection suppression and useful output delivery for a prescribed allocation.

The approach is first validated through full-wave simulation and subsequently demonstrated experimentally in a four-port wave-chaotic microwave cavity with two coherently driven input ports and two output ports. For operation with frequency selection, representative one-port-dominant and equal-power allocations are demonstrated using scenario-specific cavity configurations and optimized operating frequencies and coherent input states. The measured complex output responses are then used to numerically evaluate 16-QAM image transmission, illustrating how the prescribed power distribution translates into either strong output-port discrimination or comparable signal recoverability at the two outputs. Additional experiments examine the prescribed-frequency condition using two different target allocations at a common carrier frequency, with a separate cavity configuration and coherent input state for each case. The calculated states satisfy the design constraints, while the measured responses show low input-side reflection and approximate the prescribed output fractions. These results characterize representative allocation capabilities under both operating conditions, including the differences between the predicted and implemented responses.

These capabilities are relevant to multiport RF systems requiring selective signal delivery or controlled power sharing among multiple receivers. In applications where the carrier frequency is prescribed by channel assignments or receiver tuning, it cannot be freely adjusted to accommodate each desired allocation. Selecting a different operating frequency to access a favorable cavity response may require coordinated retuning of the transmitter and receivers and may be incompatible with the selected RF passband. Consequently, allocation states obtained at different frequencies do not by themselves establish the ability to redistribute power while retaining the assigned carrier. Prescribed-frequency operation therefore addresses whether different target output-power distributions can be realized at a common carrier through cavity-configuration and coherent-input selection under specified reflection and allocation tolerances. This capability is relevant when the intended receiving ports or their relative power requirements change while the carrier remains unchanged. By considering both frequency-selectable and prescribed-frequency operation, the proposed framework relates the available control variables to practical requirements for multiport signal delivery.

## II. Theory And Methodology of Reflection-Constrained Coherent Signal Allocation

### *A. Multiport Scattering Formulation*

Consider a four-port linear scattering system, in which ports 1 and 3 form the coherently driven input set $I = \{1, 3\}$, while ports 2 and 4 constitute the output set $O = \{2, 4\}$. Let $\alpha$ denote the cavity configuration. Here, $\alpha$ is a general configuration descriptor that may represent a collection of physical parameters or identify one of several discrete configurations. Its physical realization is specified for each simulation or experimental case. The power-normalized incident and outgoing waves are related through the frequency- and configuration-dependent scattering matrix as [22]

$$\mathbf{b} = \mathbf{S}(f,\alpha)\mathbf{a}, \tag{1}$$

where $\mathbf{a} = \left[a_1, a_2, a_3, a_4\right]^T$ and $\mathbf{b} = \left[b_1, b_2, b_3, b_4\right]^T$. Because the output ports are not externally excited, $\mathbf{a}_O = 0$, and the scattering relation can be partitioned as

$$\mathbf{b}_I = \mathbf{R}(f,\alpha)\mathbf{a}_I, \; \mathbf{b}_O = \mathbf{T}(f,\alpha)\mathbf{a}_I, \tag{2}$$

where

$$\mathbf{a}_I = \begin{bmatrix} a_1 \\ a_3 \end{bmatrix}, \; \mathbf{b}_I = \begin{bmatrix} b_1 \\ b_3 \end{bmatrix}, \; \mathbf{b}_O = \begin{bmatrix} b_2 \\ b_4 \end{bmatrix}, \tag{3}$$

and

$$\begin{aligned} \mathbf{R}(f,\alpha) &= \begin{bmatrix} S_{11}(f,\alpha) & S_{13}(f,\alpha) \\ S_{31}(f,\alpha) & S_{33}(f,\alpha) \end{bmatrix}, \\ \mathbf{T}(f,\alpha) &= \begin{bmatrix} S_{21}(f,\alpha) & S_{23}(f,\alpha) \\ S_{41}(f,\alpha) & S_{43}(f,\alpha) \end{bmatrix}. \end{aligned} \tag{4}$$

Here, $\mathbf{R}$ describes scattering back toward the driven ports, whereas $\mathbf{T}$ governs transmission toward the designated output ports. Such a multiport-network representation provides a natural description of strongly coupled cavity-backed systems in which the accessible ports interact through a complex reverberant environment [23].

The coherent input is parameterized using two independent degrees of freedom,

$$\mathbf{a}_I = \sqrt{P_{in}}\,\mathbf{v}(\theta,\phi), \tag{5}$$

with

$$\mathbf{v}(\theta,\phi) = \begin{bmatrix} \cos\theta \\ e^{j\phi}\sin\theta \end{bmatrix}, \; 0 \le \theta \le \frac{\pi}{2}, \; -\pi \le \phi \le \pi. \tag{6}$$

Because $\left\|\mathbf{v}\right\|_2^2 = 1$, the total incident power remains fixed while its relative amplitude and phase are redistributed between the two driven ports. The parameters $\theta$ and $\phi$ specify the coherent input state, whereas $f$ and $\alpha$ determine the scattering response to which that state is applied.

### *B. Reflection, Output, and Energy Balance*

Let $\mathbf{x} = (f,\alpha,\theta,\phi)$ denote a candidate operating state. For a unit-normalized coherent excitation, the fraction of incident power scattered back toward the driven ports is defined as

$$\eta_{ref}(\mathbf{x}) = \left\|\mathbf{R}(f,\alpha)\mathbf{v}(\theta,\phi)\right\|_2^2. \tag{7}$$

The corresponding output response is

$$\mathbf{u}(\mathbf{x}) = \mathbf{T}(f,\alpha)\mathbf{v}(\theta,\phi) = \begin{bmatrix} u_2(\mathbf{x}) \\ u_4(\mathbf{x}) \end{bmatrix}. \tag{8}$$

The normalized powers delivered to ports 2 and 4 are therefore

$$\eta_2(\mathbf{x}) = \left|u_2(\mathbf{x})\right|^2, \; \eta_4(\mathbf{x}) = \left|u_4(\mathbf{x})\right|^2, \tag{9}$$

and the total useful output fraction is

$$\eta_{out}(\mathbf{x}) = \eta_2(\mathbf{x}) + \eta_4(\mathbf{x}). \tag{10}$$

The remaining fraction is defined as

$$\eta_{loss}(\mathbf{x}) = 1 - \eta_{ref}(\mathbf{x}) - \eta_{out}(\mathbf{x}). \tag{11}$$

Here, $\eta_{loss}$ accounts for power not returned through the driven ports or delivered to the designated output ports, including dissipation within the scattering system. This decomposition separates reflection suppression from useful transmission: a reduction in reflected power does not necessarily produce an equal increase in delivered output power. The three contributions are evaluated separately when characterizing the selected operating states.

In the ideal limit, $\eta_{ref} = 0$, the coherent excitation satisfies the reflectionless condition associated with the selected input-channel partition. In practice, the degree of reflection suppression can instead be prescribed through a finite threshold as described below.

### *C. Prescribed Output-Power Allocation*

To describe how the useful output power is distributed between the two output ports, the normalized output fractions are defined for states with $\eta_{out}(\mathbf{x}) > 0$ as

$$F_2(\mathbf{x}) = \frac{\eta_2(\mathbf{x})}{\eta_2(\mathbf{x}) + \eta_4(\mathbf{x})},\ F_4(\mathbf{x}) = \frac{\eta_4(\mathbf{x})}{\eta_2(\mathbf{x}) + \eta_4(\mathbf{x})}, \tag{12}$$

with $F_2 + F_4 = 1$. A desired allocation is specified by

$$\mathbf{q} = \begin{bmatrix} q_2 \\ q_4 \end{bmatrix},\ q_2, q_4 \geq 0,\ q_2 + q_4 = 1, \tag{13}$$

where, for example, $\mathbf{q} = [1,0]^T$ corresponds to dominant delivery toward port 2, whereas $\mathbf{q} = [0.5,0.5]^T$ represents equal power allocation between the two output ports. For a general fractional target, the allocation error is defined as

$$E_{alloc}(\mathbf{x}) = \sqrt{\left(F_2(\mathbf{x}) - q_2\right)^2 + \left(F_4(\mathbf{x}) - q_4\right)^2}. \tag{14}$$

Thus, the proposed formulation is not restricted to selecting a single output port, but allows a prescribed fractional distribution among simultaneously active output channels.

### *D. Reflection-Constrained Operating-State Optimization*

Reflection suppression, prescribed output-power allocation, and useful output delivery represent distinct aspects of the multiport response. The proposed framework imposes reflection and allocation constraints as explicit feasibility requirements and selects an operating state that maximizes the useful output power.

Let $\mathcal{B}$ denote the admissible frequency set and $\mathcal{C}$ the set of cavity configurations considered in the search. The coherent-input parameter domains are $\Theta = [0, \pi/2]$ and $\Phi = [-\pi, \pi]$. Two operating conditions are considered. When frequency selection is available, the search domain is $\mathcal{X}_{sel} = \mathcal{B} \times \mathcal{C} \times \Theta \times \Phi$. When the operating frequency is prescribed as $f_0$, the domain is restricted to $\mathcal{X}_{pres} = \{f_0\} \times \mathcal{C} \times \Theta \times \Phi$. Thus, the prescribed-frequency condition removes frequency as an adjustable variable while retaining cavity-configuration and coherent-input selection. The same notation $\mathbf{x} = (f, \alpha, \theta, \phi)$ applies to both conditions, with $f = f_0$ in the latter case. In the following, $\mathcal{X}$ denotes the search domain appropriate to the operating condition under consideration.

For prescribed reflection and allocation tolerances, the feasible set is defined as

$$\mathcal{F} = \left\{ \mathbf{x} \in \mathcal{X} : \begin{array}{c} \eta_{out}(\mathbf{x}) > 0, \\ \eta_{ref}(\mathbf{x}) \leq \gamma_{\max}\ , \\ E_{alloc}(\mathbf{x}) \leq \varepsilon_{alloc} \end{array} \right\}. \tag{15}$$

Here, $\gamma_{\max}$ denotes the maximum allowable input-side reflected fraction, whereas $\varepsilon_{alloc}$ specifies the admissible deviation from the prescribed output-power distribution. Unless otherwise stated, the reflection threshold is set to $\gamma_{\max} \approx 0.0316$, corresponding to –15 dB, and the allocation tolerance is set to $\varepsilon_{alloc} = 0.02$. Any case-specific reflection threshold, including that used for the prescribed-frequency demonstration, is specified with the corresponding results. Provided that $\mathcal{F}$ is nonempty, the optimum operating state is then selected according to

$$\tilde{\mathbf{x}} \in \underset{\mathbf{x} \in \mathcal{F}}{\arg\max}\ \eta_{out}(\mathbf{x}). \tag{16}$$

Accordingly, $\tilde{\mathbf{x}} = (\tilde{f}, \tilde{\alpha}, \tilde{\theta}, \tilde{\phi})$, and the corresponding coherent excitation is $\tilde{\mathbf{v}} = \mathbf{v}(\tilde{\theta}, \tilde{\phi})$. For prescribed-frequency operation, $\tilde{f} = f_0$. The existence of a feasible state depends on the target allocation, the available scattering responses, and the specified tolerances. Because the useful output power is maximized subject to the allocation constraint, the selected operating state generally lies on or near the allocation-tolerance boundary, so the resulting allocation error approaches the prescribed tolerance rather than zero.

The optimization is evaluated using configuration-dependent scattering matrices obtained from full-wave simulation or measurement. The configuration search is restricted to the considered set $\mathcal{C}$. A case evaluated for one selected configuration is represented by a singleton set $\mathcal{C} = \{\alpha'\}$, whereas a search involving several configurations includes their respective scattering matrices.

The optimization problem in (16) is addressed numerically using a two-stage coarse-to-fine grid search. For each frequency-configuration pair included in the search, coarse search is carried out at every sampled frequency over the full coherent-input parameter ranges of $\theta$ and $\phi$. The coarse grid contains 181 points along each parameter, corresponding to angular resolutions of $0.5^{\circ}$ in $\theta$ and $2^{\circ}$ in $\phi$, and therefore evaluates 32,761 coherent states for each frequency-configuration pair. For every candidate state, the reflected fraction, output fractions, total delivered output, loss, and allocation error are evaluated, and only the states satisfying both constraints in (15) are retained. For each evaluated frequency-configuration pair, the feasible state providing the largest $\eta_{out}$ is identified. These candidates are then compared across the considered pairs to select the best coarse operating state $(f_c, \alpha_c, \theta_c, \phi_c)$. A local fine search then refines the coherent-input parameters while holding $f = f_c$ and $\alpha = \alpha_c$. Specifically, $\theta$ and $\phi$ are searched within $\pm 2^{\circ}$ of the coarse solution using 81 and 121 grid points, respectively. The same reflection and allocation constraints are imposed on the refined candidates, and the state providing the largest $\eta_{out}$ is retained. For prescribed-frequency operation, the frequency is held at $f_0$ throughout both stages.

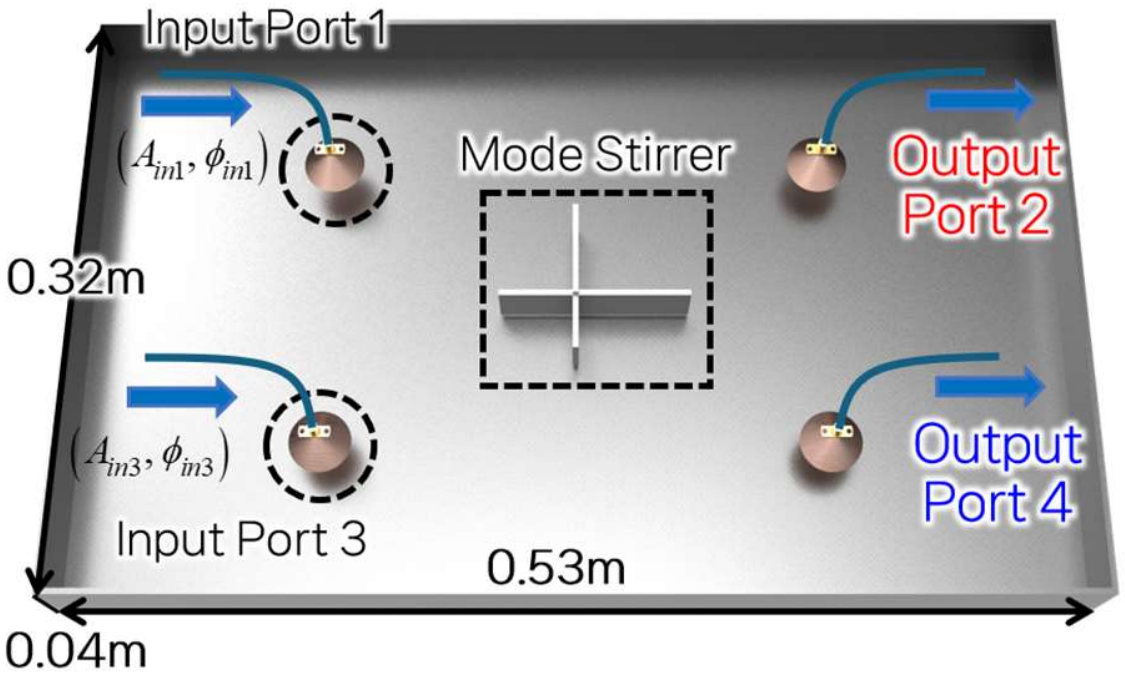

Fig. 1. Four-port quasi-2D wave-chaotic cavity used for full-wave validation of the proposed coherent signal allocation framework.

Once the operating state has been determined, its spectral response is evaluated at neighboring frequencies while holding both the cavity configuration and coherent input state fixed. The resulting reflected fraction is

$$\tilde{\eta}_{ref}(f) = \left\| \mathbf{R}(f, \tilde{\alpha}) \tilde{\mathbf{v}} \right\|_2^2, \tag{17}$$

while the normalized power delivered to output port $n \in O$ is

$$\tilde{\eta}_n(f) = \left| \left[ \mathbf{T}(f, \tilde{\alpha}) \tilde{\mathbf{v}} \right]_n \right|^2, \tag{18}$$

where the subscript $n$ identifies the component associated with output port $n$. The corresponding total output fraction is

$$\tilde{\eta}_{out}(f) = \sum_{n \in O} \tilde{\eta}_n(f). \tag{19}$$

These spectra characterize the response of the selected configuration and coherent excitation, rather than independently reoptimized states at each frequency. The same spectral evaluation can be applied to an operating state designed for a prescribed frequency.

### *E. Pareto-Analysis of the Reflection-Output Trade-Off*

The operating state is selected through the reflection-constrained optimization described in Section II-D. Separately, a Pareto analysis characterizes the trade-off between reflection suppression and useful output delivery for a prescribed allocation without imposing a particular reflection threshold. For the search domain under consideration, the allocation-feasible set is defined as

$$\mathcal{A} = \left\{ \mathbf{x} \in \mathcal{X} : \eta_{out}(\mathbf{x}) > 0, E_{alloc}(\mathbf{x}) \leq \varepsilon_{alloc} \right\}. \tag{20}$$

Thus, $\mathcal{F} \subseteq \mathcal{A}$, with $\mathcal{F}$ obtained by additionally imposing the reflection requirement $\eta_{ref} \leq \gamma_{\max}$. Unlike the operating-point search in (15)-(16), the reflection threshold is therefore not applied when constructing $\mathcal{A}$.

Within $\mathcal{A}$, lower reflected power and higher useful output power are simultaneously desirable. A state $\mathbf{x} \in \mathcal{A}$ is regarded as Pareto-optimal if no other allocation-feasible state provides both a smaller or equal reflected fraction and a larger or equal useful output fraction, with at least one strict improvement. The corresponding Pareto set is therefore

$$\mathcal{P} = \left\{ \mathbf{x} \in \mathcal{A} : \begin{array}{c} \nexists\, \mathbf{y} \in \mathcal{A} \text{ such that} \\ \eta_{ref}(\mathbf{y}) \leq \eta_{ref}(\mathbf{x}), \\ \eta_{out}(\mathbf{y}) \geq \eta_{out}(\mathbf{x}), \\ \text{with at least one inequality strict} \end{array} \right\}. \tag{21}$$

The resulting Pareto front describes the best reflection-output trade-off within the stated search domain and allocation tolerance, independently of the chosen reflection threshold. The loss fraction associated with each state follows from the energy balance in (11); Pareto optimality is defined with respect to reflected and useful output power.

For numerical analysis, the Pareto front is constructed from the allocation-feasible coarse-search candidates. Its interpretation therefore depends on the frequencies and configurations included in the analysis. A front evaluated for a selected configuration characterizes that configuration, whereas a front constructed from several configurations characterizes the combined candidate set. This analysis is used to interpret the competition between reflection suppression and useful output delivery and to place the selected operating state within the corresponding solution space.

### *F. Output-Channel Communication-Quality Evaluation*

Beyond the power-domain characterization, the selected coherent state can also be evaluated in terms of its ability to convey a modulated signal at the designated output ports. This provides a link between the prescribed output-power allocation and the resulting signal recoverability. In the experimental evaluation of Section IV, the measured complex output responses at the selected operating frequency are therefore treated as narrowband channel coefficients for a digital-modulation test, following an electromagnetic-compliant representation that connects the physical electromagnetic response to a conventional communication-channel model [24]. A grayscale image is first converted into an 8-bit binary sequence and mapped onto Gray-coded 16-QAM symbols $s[k]$ , normalized such that $\mathbb{E}\left\{ |s[k]|^2 \right\} = 1$ [25]. For output port $n \in O$, the received symbol sequence is modeled as

$$r_n[k] = g_n s[k] + n_n[k], \tag{22}$$

where $g_n$ denotes the complex output-channel coefficient obtained from the measured response at $\tilde{f}$, and $n_n[k]$ represents additive complex Gaussian noise. The same noise power is applied to both output channels so that the resulting difference in signal quality primarily reflects the output-power contrast produced by the optimized coherent excitation.

The received symbols are equalized using the corresponding complex channel coefficients,

$$\hat{s}_n[k] = \frac{r_n[k]}{g_n}, \; n \in O. \tag{23}$$

The resulting modulation quality is quantified using the RMS error-vector magnitude (EVM),

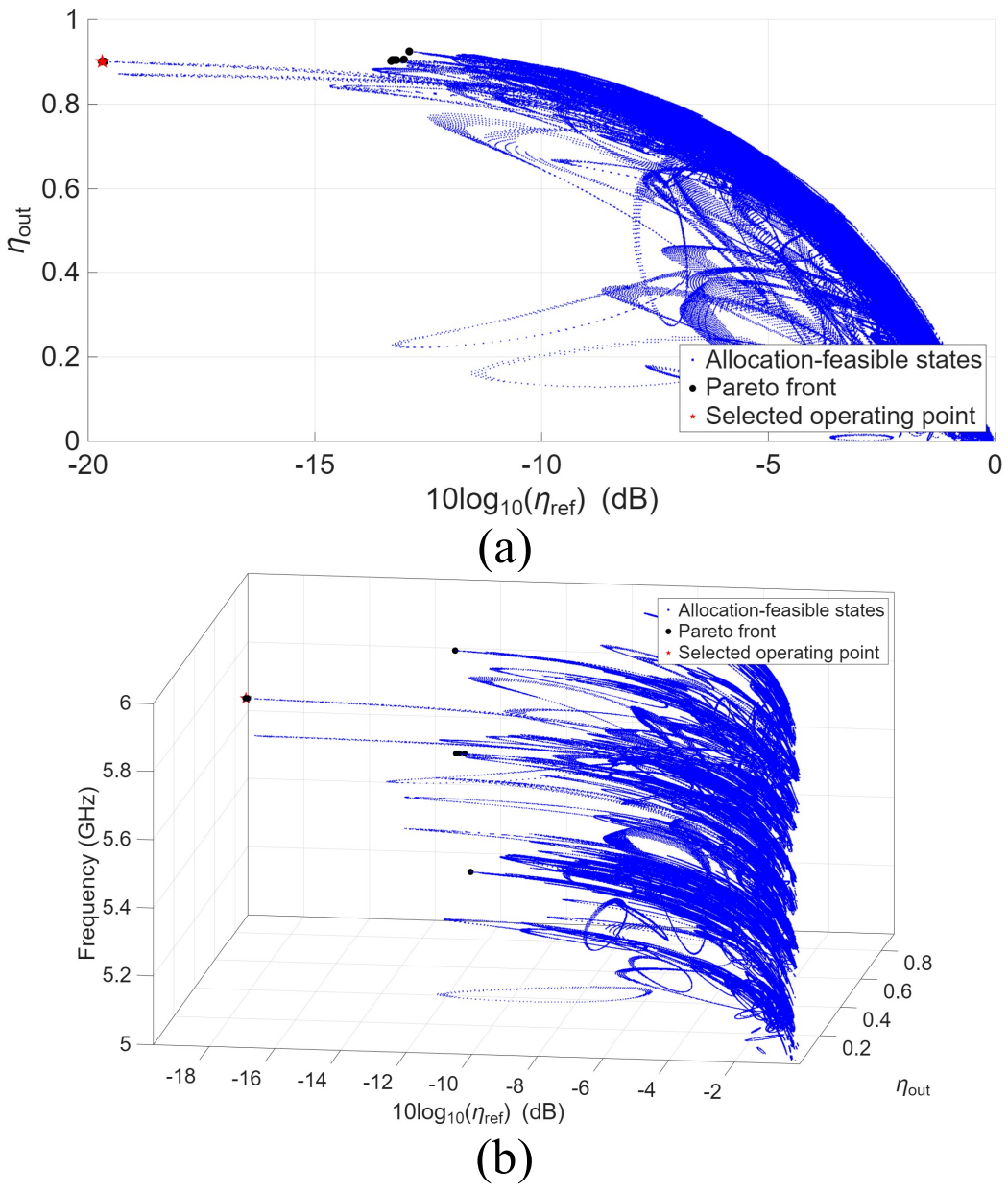

Fig. 2. Reflection-output trade-off for the prescribed target allocation. (a) Two-dimensional Pareto representation of the allocation-feasible states. (b) Frequency-resolved three-dimensional representation of the same states.

$$\mathrm{EVM}_n = \sqrt{\sum_{k=1}^{N} \left|\hat{s}_n[k]-s[k]\right|^2 \Big/ \sum_{k=1}^{N} \left|s[k]\right|^2}\,, \tag{24}$$

where $N$ denotes the number of transmitted symbols. The bit-error rate (BER) and symbol-error rate (SER) after hard-decision 16-QAM demodulation are respectively defined as

$$\mathrm{BER}_n = \frac{N_{bit,err,n}}{N_{bit}}\,,\; SER_n = \frac{N_{sym,err,n}}{N_{sym}}\,. \tag{25}$$

These metrics are used to determine whether the output-power contrast established by the optimized coherent state translates into a corresponding difference in the recoverability of the modulated signal at the two output ports.

## III. FULL-WAVE SIMULATION VALIDATION

To validate the proposed framework for prescribed output-power allocation under a reflection constraint, full-wave electromagnetic simulations are performed in CST Studio Suite using the four-port quasi-2D wave-chaotic cavity shown in Fig. 1. The metallic cavity has dimensions of $0.53 \times 0.32 \times 0.04$ $m^3$, with a mode stirrer positioned near its center to produce a strongly multimodal scattering environment. Four ports are distributed over the cavity, of which ports 1 and 3 are designated as the coherently driven input ports, while ports 2 and 4 constitute the output ports. The relative amplitudes and phases applied to ports 1 and 3 are determined using the optimization procedure described in Section II, whereas ports 2 and 4 remain unexcited and serve as the output channels. This reduced-dimensional platform preserves the key physics relevant to reflection-constrained allocation while providing a mechanically accessible and repeatable apparatus with well-defined ports, straightforward instrumentation, and efficient parametric control. Consequently, the quasi-2D configuration enables a clear proof-of-concept demonstration of coherent and programmable power routing, without loss of generality for extension to fully 3D enclosures. For this validation case, let $\alpha_{\mathrm{III}}$ denote the cavity configuration shown in Fig. 1. The search is performed over frequency and coherent-input parameters for this configuration, corresponding to $\mathcal{C} = \{\alpha_{\mathrm{III}}\}$ in Section II-D.

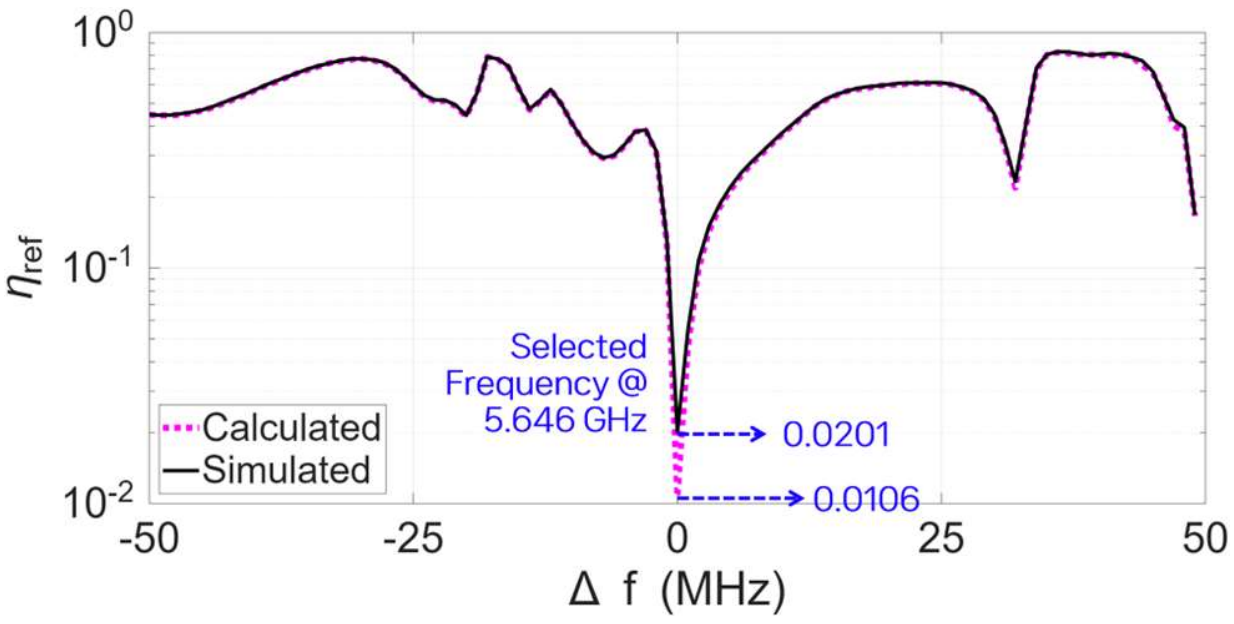

Fig. 3. Comparison of the normalized input-side outgoing power obtained from the S-matrix-based calculation and direct simulation for the 0.2:0.8 target allocation.

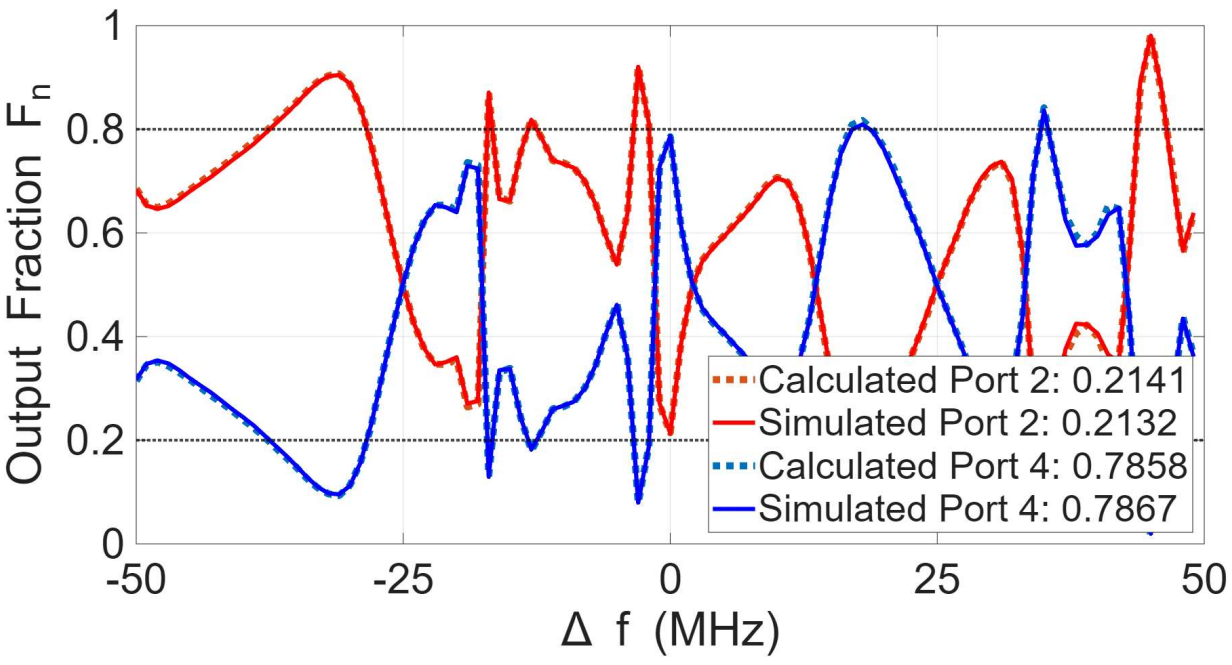

Fig. 4. Output-power fractions at ports 2 and 4 for the optimized coherent excitation.

As a representative allocation scenario, a target output-power distribution of $\mathbf{q} = [0.2,0.8]^T$ is considered, corresponding to 20% and 80% of the delivered output power being directed to ports 2 and 4, respectively. For each candidate state $\mathbf{x} = (f, \alpha_{\mathrm{III}}, \theta, \phi)$, the reflected fraction $\eta_{ref}$, delivered output fraction $\eta_{out}$, and allocation error $E_{alloc}$ are evaluated from the simulated four-port scattering matrix $\mathbf{S}(f, \alpha_{\mathrm{III}})$. Candidates with $\eta_{out} > 0$ satisfying $E_{alloc} \leq \varepsilon_{alloc}$ form the allocation-feasible set $\mathcal{A}$ used for the Pareto analysis. Fig. 2(a) projects the allocation-feasible coarse-search states for the cavity configuration $\alpha_{\mathrm{III}}$ onto the reflection-output plane, where each point represents a distinct combination of frequency and coherent-input parameters. Although frequency is not explicitly displayed in this two-dimensional representation, it remains associated with each candidate state. The black markers identify the Pareto-optimal states extracted from the allocation-feasible coarse-search set. For the present 0.2:0.8 target, multiple Pareto-optimal states are obtained, revealing a clear trade-off between reflection suppression and useful output delivery. In particular, states with lower $\eta_{ref}$ do not necessarily provide the largest $\eta_{out}$, whereas increasing the delivered output can require accepting a higher reflected fraction. Consequently, no single allocation-feasible state simultaneously minimizes reflection and maximizes delivered output within the evaluated coarse-search candidate set.

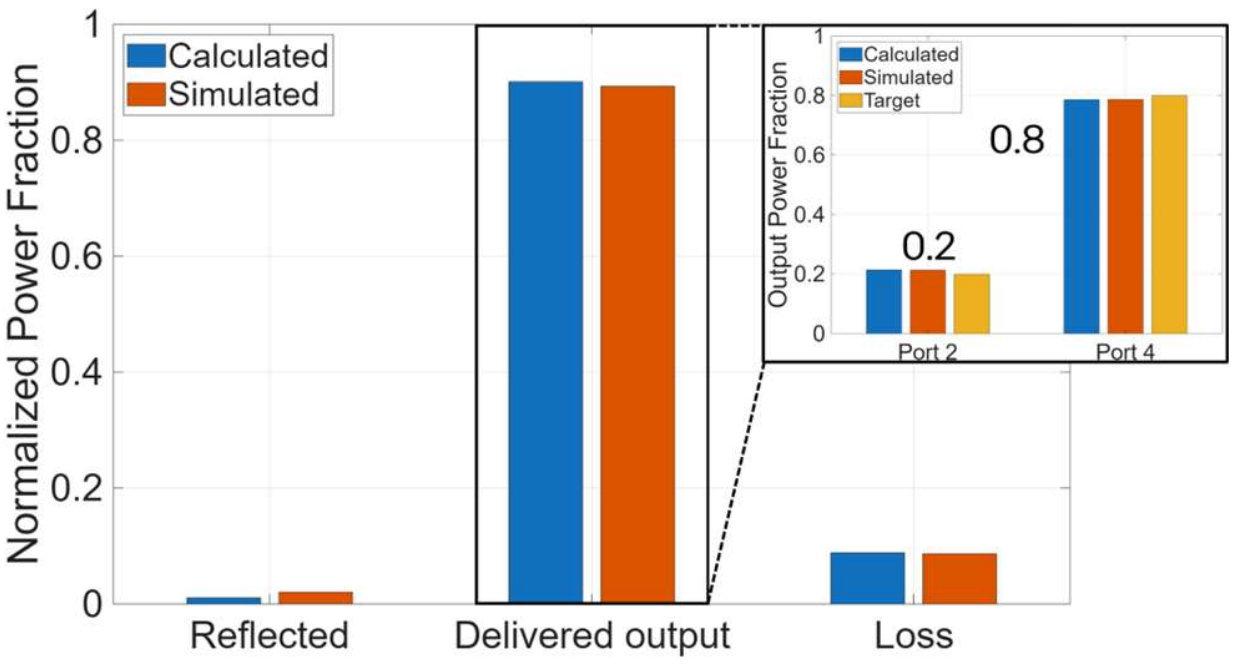

Fig. 5. Normalized power budget at the optimized operating frequency of 5.646 GHz. The inset shows the distribution of the delivered output power between ports 2 and 4 together with the prescribed target allocation.

Fig. 2(b) presents the same allocation-feasible states in a three-dimensional representation with frequency included as the third coordinate showing the spectral locations of the sampled Pareto-optimal states and the selected operating state. This frequency-resolved view reveals how the reflection-output trade-off evolves throughout the searched frequency range and identifies the spectral region from which the final operating state emerges. Frequency serves only as a search coordinate and is not treated as an additional Pareto objective; Pareto optimality remains defined with respect to minimizing $\eta_{ref}$ and maximizing $\eta_{out}$. The blue points and black Pareto markers in Figs. 2(a) and 2(b) are obtained from the global coarse search over the sampled frequencies and coherent-input parameters for $\alpha_{\mathrm{III}}$, whereas the red marker denotes the final operating state obtained after imposing both the reflection and allocation constraints and subsequently performing the local fine search described in Section II-D.

For the selected allocation target, the numerical search identifies an operating state at $\tilde{f} = 5.646$ GHz, with $\tilde{\theta} = 22.55^{\circ}$ and $\tilde{\phi} = -174.8^{\circ}$. The resulting coherent state determines the relative excitation amplitudes and phase at ports 1 and 3 according to (6). This excitation is applied directly in the full-wave model, and the resulting response is compared with the scattering-matrix prediction. For the spectral comparisons in Figs. 3 and 4, both the cavity configuration $\alpha_{\mathrm{III}}$ and the coherent input state $\tilde{\mathbf{v}}$ are held constant while frequency is swept. Dashed curves denote S-matrix-based calculated responses, whereas solid curves denote the direct full-wave simulated responses.

Fig. 3 compares the input-side outgoing-power ratio ($\eta_{ref}$) obtained from the S-matrix-based calculation and the direct full-wave simulation. The dashed curve represents the calculated response, while the solid curve represents the direct full-wave simulation. The two spectra exhibit close agreement over the considered ±50 MHz interval around the optimized frequency. At 5.646 GHz, the calculated reflected fraction reaches approximately $1.06 \times 10^{-2}$, whereas the direct full-wave simulation yields approximately $2.01 \times 10^{-2}$. Although the deepest reflection minimum shows a quantitative difference, both results exhibit a pronounced suppression of input-side scattering at the selected operating frequency, and the spectral responses away from the minimum closely coincide. This comparison confirms that the reflection-suppressed coherent state identified from the S-matrix description is reproduced by direct simultaneous excitation of the full-wave model.

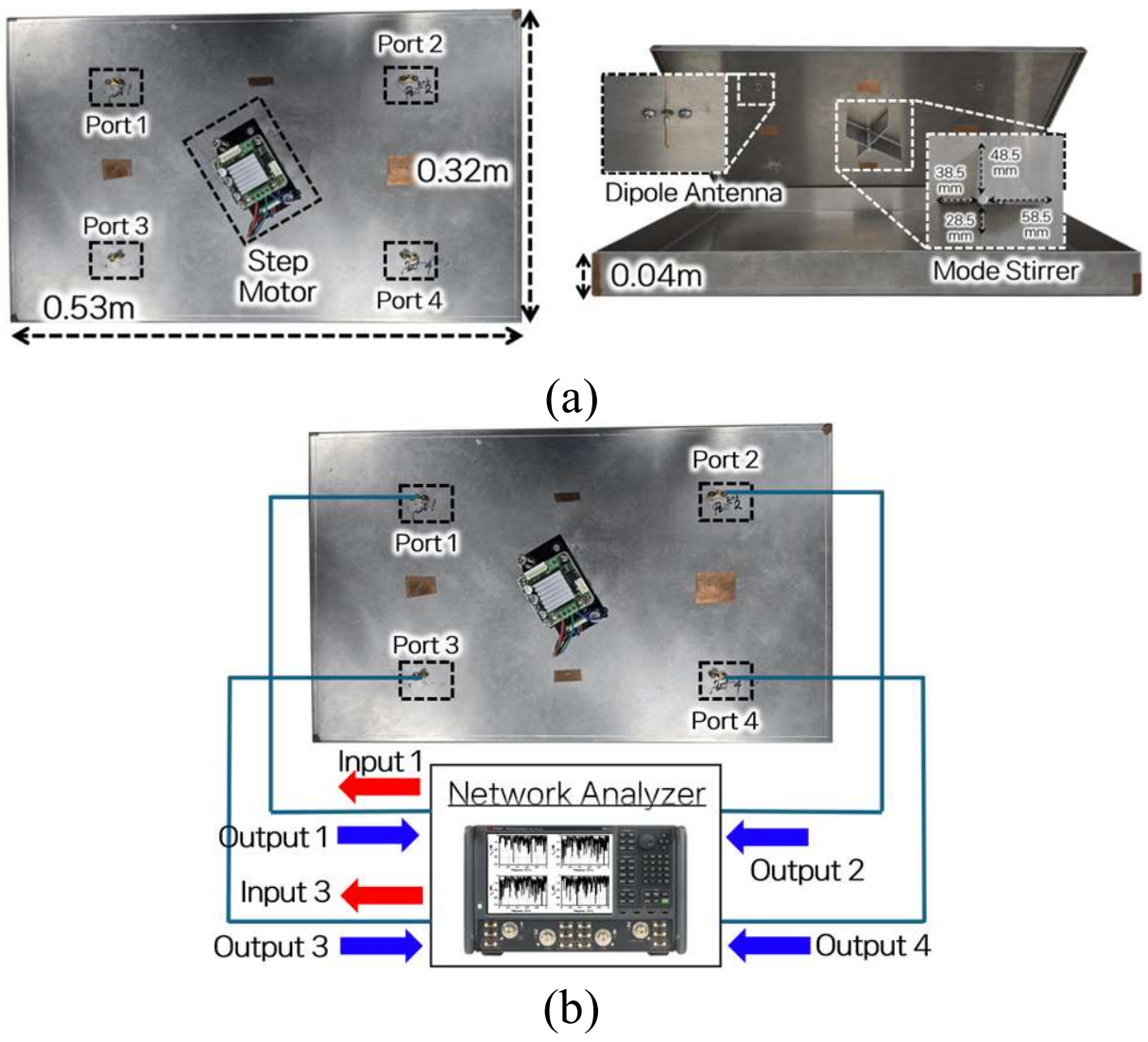

Fig. 6. (a) Experimental four-port quasi-2D wave-chaotic cavity and (b) measurement configuration for simultaneous coherent excitation and output characterization.

The corresponding output-power allocation is shown in Fig. 4 in terms of the fractional output powers $F_2$ and $F_4$. The S-matrix-based calculation and the direct full-wave simulation exhibit nearly overlapping spectral responses. At the selected operating frequency, the S-matrix-based calculation gives $F_2 = 0.2141$, $F_4 = 0.7858$, while the direct full-wave simulation yields $F_2 = 0.2132$, $F_4 = 0.7867$, where both results closely reproduce the prescribed target of 0.2:0.8. Together with the reflection results in Fig. 3, these results demonstrate suppressed input-side scattering and an output-power distribution close to the prescribed allocation at the selected operating state. The agreement confirms that the fractional allocation predicted from $\mathbf{S}(f, \alpha_{\mathrm{III}})$ is reproduced by applying the selected coherent excitation directly to the same cavity configuration in the full-wave model.

Fig. 5 provides a more detailed power-budget comparison at 5.646 GHz. The incident power is decomposed into three contributions: the fraction reflected back toward the driven ports, the fraction delivered to output ports 2 and 4, and the fraction dissipated within the cavity. The calculated and simulated results are shown by the two adjacent bars for each contribution, respectively. Both evaluations indicate that the dominant portion of the incident power is delivered to the designated output ports, while the reflected and dissipated fractions remain comparatively small. The inset further resolves the delivered output into the individual contributions at ports 2 and 4 and compares them with the prescribed 0.2:0.8 allocation. The close agreement between the calculated and simulated power fractions demonstrates that the optimization result obtained solely from the four-port scattering matrix correctly predicts the response produced by explicit coherent excitation in the full-wave model.

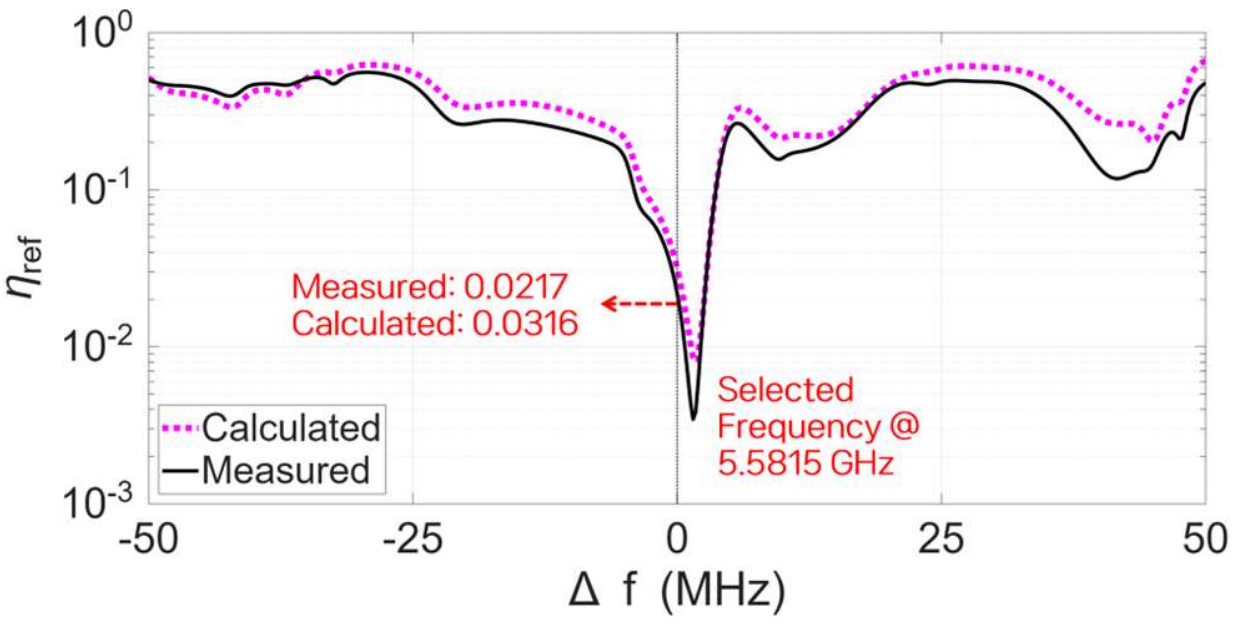

Fig. 7. Measured and calculated input-side reflected fraction for the one-port-dominant allocation.

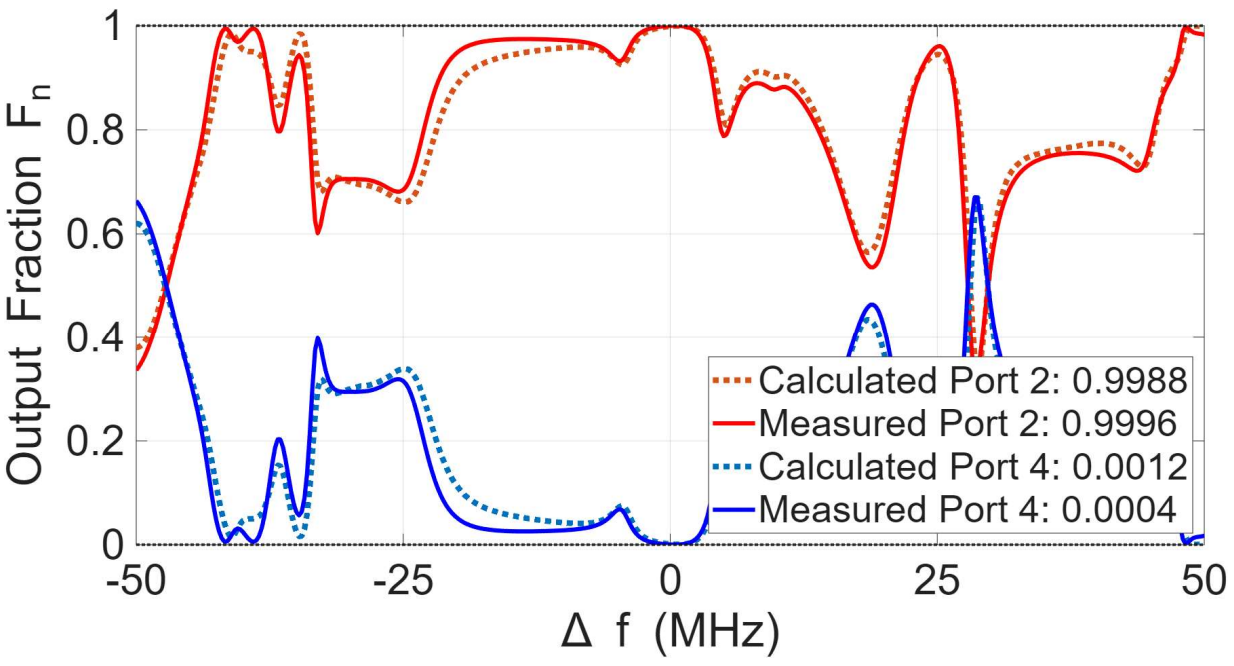

Fig. 8. Measured and calculated output-power fractions at ports 2 and 4 for the one-port-dominant target $\mathbf{q} = [1,0]^T$.

## IV. EXPERIMENTAL VALIDATION OF PRESCRIBED SIGNAL ALLOCATION

Following the full-wave validation in Section III, the proposed framework is experimentally assessed for prescribed output-power allocation under a reflection constraint. In this section, the operating frequency is available for selection, and the two allocation scenarios are demonstrated using scenario-specific cavity configurations and coherent input states. The experiments use the four-port quasi-2D wave-chaotic cavity shown in Fig. 6(a), which has the same nominal geometry and port arrangement as the full-wave model used in Section III. Four dipole antennas serve as accessible scattering channels, with ports 1 and 3 designated as the coherently driven inputs and ports 2 and 4 as the outputs. An internal mode stirrer actuated by a step motor provides control over the cavity configuration. Different stirrer settings therefore realize different values of the configuration descriptor $\alpha$ introduced in Section II.

The experimental measurement arrangement is shown in Fig. 6(b). A Keysight PNA-X N5242B vector network analyzer is connected to the four cavity ports and is used both to characterize the four-port scattering matrix and to implement the coherent excitation. The full scattering matrix $\mathbf{S}(f,\alpha)$ is first measured over the frequency range of interest. The corresponding data are then used to search over frequency and the coherent-input parameters according to the procedure in Section II-D, seeking the largest useful output fraction among the candidates considered satisfying the reflection and allocation requirements. After the operating state $\left(\tilde{f},\tilde{\alpha},\tilde{\theta},\tilde{\phi}\right)$ is determined, the two coherent source channels of the PNA-X simultaneously excite ports 1 and 3 with the selected relative amplitudes and phase. The outgoing waves at the driven ports and the signals delivered to ports 2 and 4 are measured through the corresponding receiver channels. The source amplitudes are adjusted to account for the measured input-cable losses so that the specified input powers are referred to the cavity reference planes. This procedure enables the scattering-matrix predictions to be compared with the directly measured response under simultaneous coherent excitation.

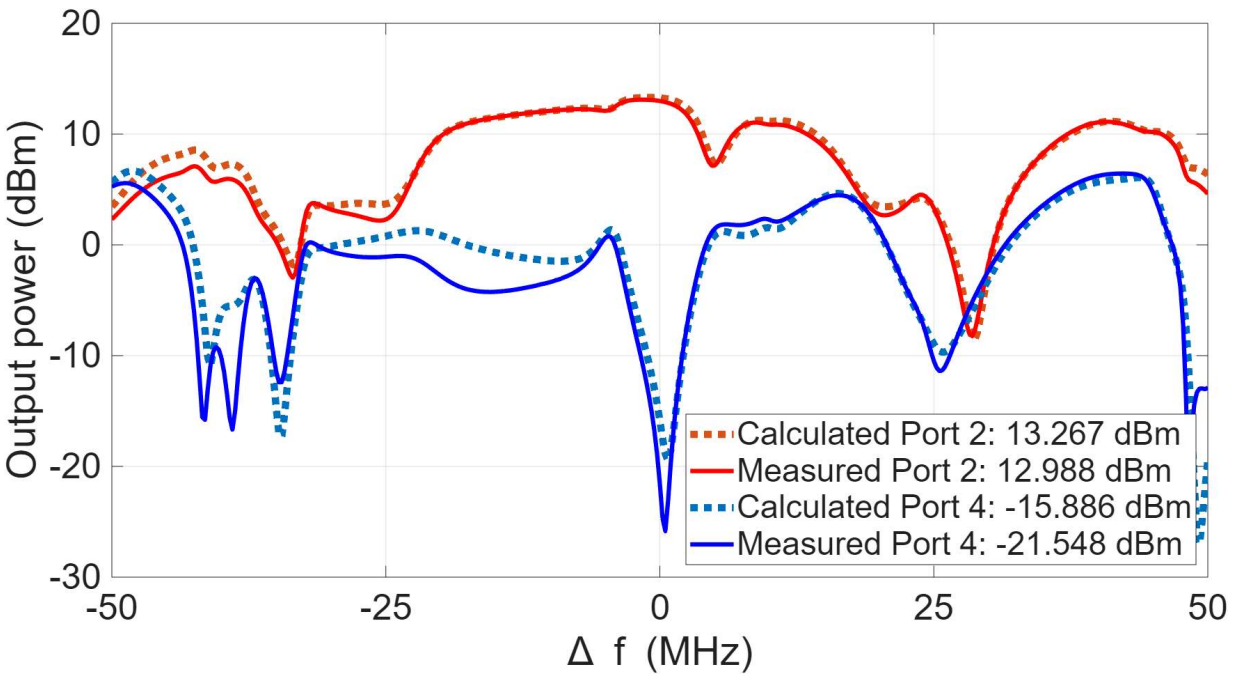

Fig. 9. Measured and calculated powers delivered to output ports 2 and 4 under the optimized one-port-dominant coherent excitation.

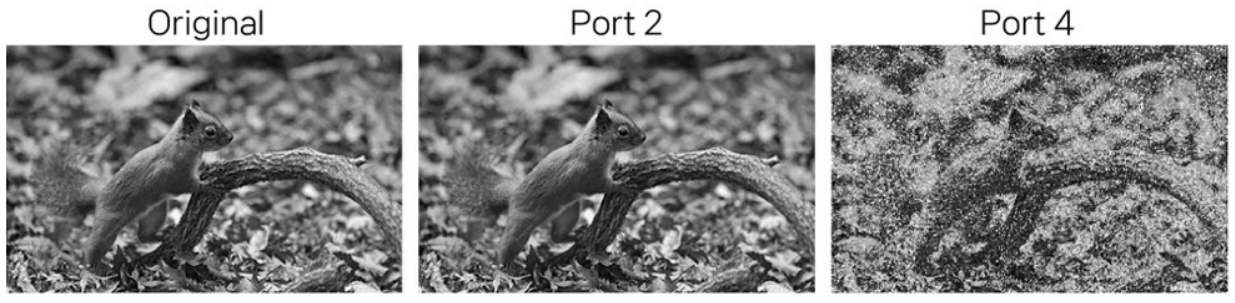

Fig. 10. Original grayscale image and reconstructed images numerically evaluated using the measured output-channel responses at ports 2 and 4 under the one-port-dominant allocation scenario.

Two representative target distributions are considered: a one-port-dominant allocation, $\mathbf{q} = [1,0]^T$, and an equal-power allocation, $\mathbf{q} = [0.5,0.5]^T$. These cases use different mode-stirrer settings and therefore correspond to different cavity configurations. For each selected configuration, the operating frequency and coherent-input parameters are determined for the corresponding target. The first case represents selective delivery toward one output, whereas the second represents balanced power sharing between two simultaneously active outputs. Together, they assess the ability of the framework to realize strongly asymmetric and symmetric output distributions under the specified reflection and allocation requirements.

For all spectral comparisons within each case, the selected cavity configuration $\tilde{\alpha}$ and coherent input state $\tilde{\mathbf{v}}$ are held constant while frequency is swept around $\tilde{f}$, consistently with (17) to (19). Thus, the plotted spectra characterize the response of the implemented operating state. Unless otherwise noted, dashed curves denote quantities calculated from the measured scattering matrix, whereas solid curves denote the corresponding directly measured responses. The communication-quality results are obtained by applying the numerical 16-QAM evaluation in Section II-F to the measured complex output responses at the selected operating frequency.

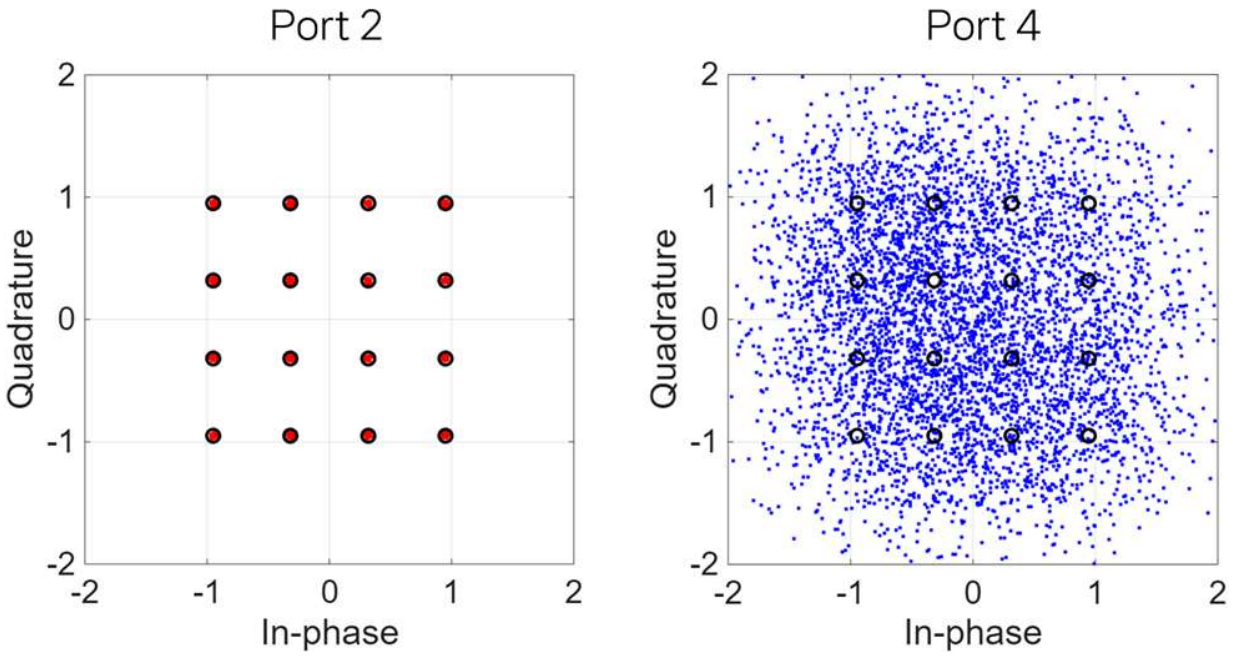

Fig. 11. Equalized 16-QAM constellations numerically evaluated using the measured output-channel responses at ports 2 and 4 under the one-port-dominant allocation scenario.

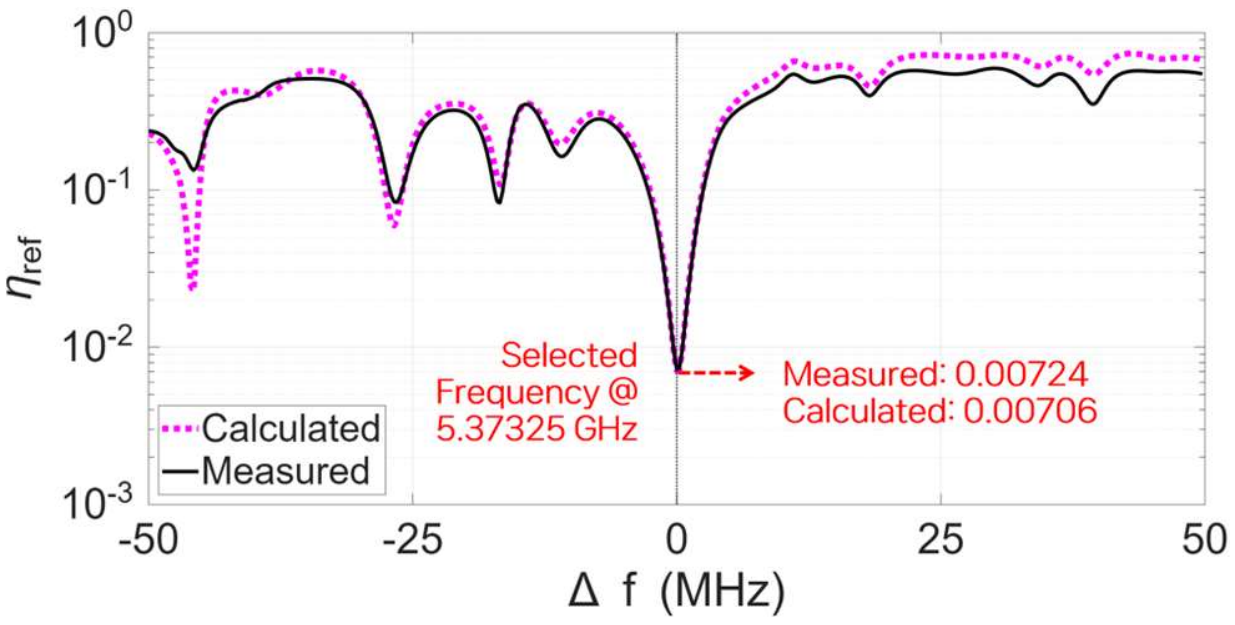

Fig. 12. Measured and calculated input-side reflected fraction for the equal-power allocation target.

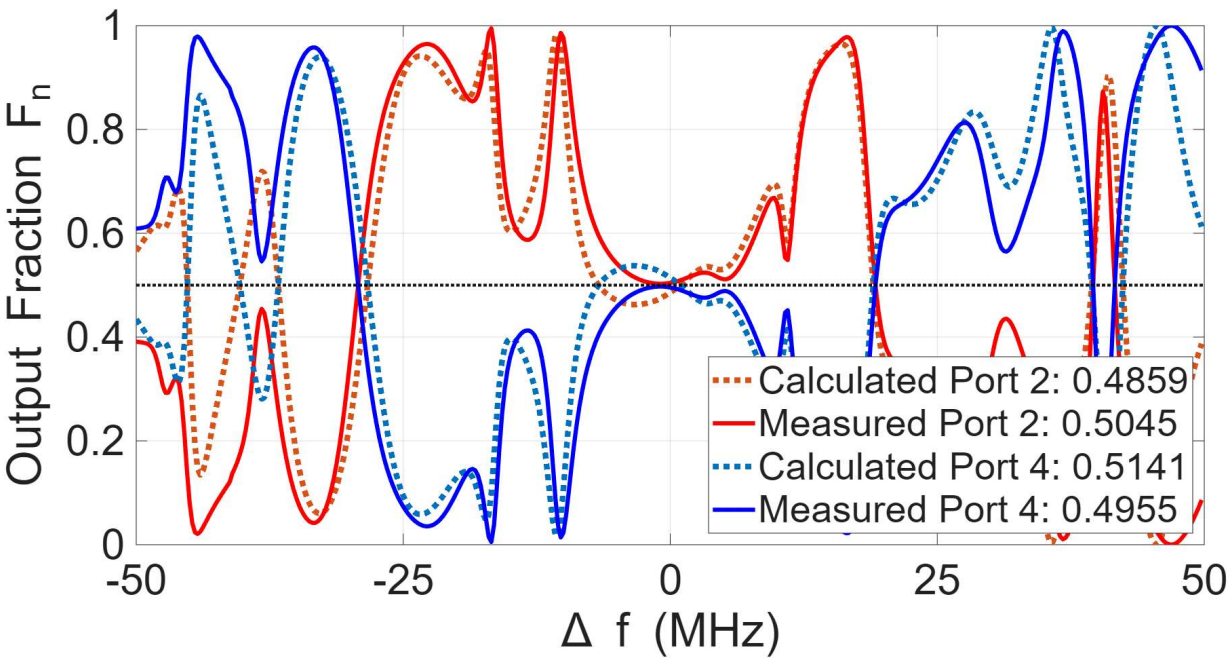

Fig. 13. Measured and calculated output-power fractions at ports 2 and 4 for the equal-power allocation target.

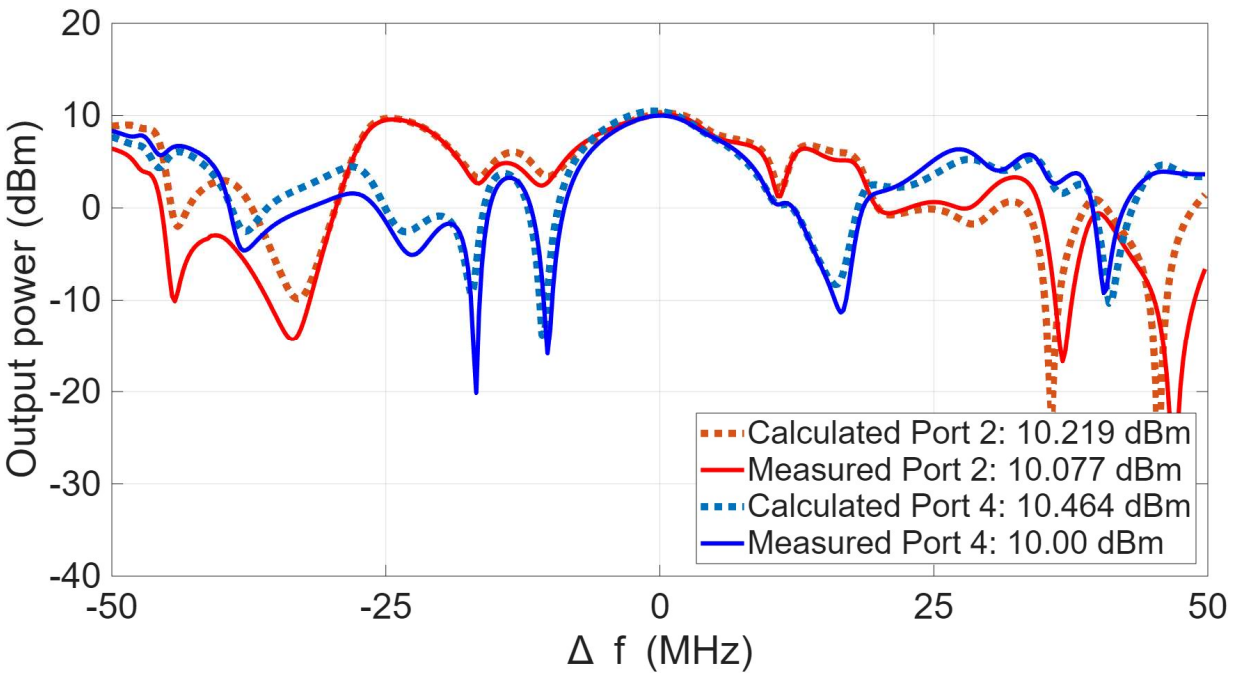

Fig. 14. Measured and calculated powers delivered to output ports 2 and 4 under the optimized equal-power allocation target.

## *A. One-Port-Dominant Allocation Scenario*

The first experimental case considers a one-port-dominant target, $\mathbf{q} = [1,0]^T$, for which the delivered output power is intended to be concentrated at port 2 while suppressing delivery to port 4. For this target, the optimization identifies an operating frequency of $\tilde{f} = 5.5815$ GHz, with coherent-input parameters $\tilde{\theta} = 12.95^\circ$, $\tilde{\phi} = 60.93^\circ$. The resulting normalized coherent input state produces an amplitude ratio of 0.2299 and the relative phase of $60.93^\circ$. For a total cavity-plane input power of 15 dBm, the corresponding powers applied at ports 1 and 3 are 14.776dBm and 2.009 dBm, respectively.

At the selected operating point, the calculated input-side reflected fraction $\eta_{ref}$ is 0.0316. As shown in Fig. 7, the calculated and directly measured responses exhibit similar frequency-dependent behavior around the selected operating frequency. At $\tilde{f}$, the measured reflected fraction decreases further to approximately 0.0217, demonstrating that the experimentally realized coherent state maintains strong suppression of scattering back into the driven ports.

The output-power allocation obtained under the same coherent excitation is shown in Fig. 8. At the optimized frequency, the calculated output fractions are $F_2 = 0.9988$ and $F_4 = 0.0012$, while the measured fractions are $F_2 = 0.9996$ and $F_4 = 0.0004$. Both distributions satisfy the allocation tolerance specified in Section II-D. The calculated result corresponds to a port-to-port power contrast of approximately 29.15 dB, and the direct measurement exhibits an even stronger output asymmetry. The agreement between the calculated and measured spectral trends demonstrates that the one-port-dominant allocation predicted for the selected cavity configuration and operating frequency is reproduced under simultaneous coherent excitation.

Fig. 9 compares the absolute output powers delivered to ports 2 and 4. The calculated power delivered to port 2 at the operating frequency is approximately 13.27 dBm, consistent with the experimentally observed value of approximately 13 dBm. In contrast, the calculated and measured powers at port 4 are −15.886 and −21.548 dBm, respectively. These results show that the strong fractional allocation toward port 2 is accompanied by substantial absolute power delivery to that port. The similar frequency-dependent features of the calculated and measured spectra further support the scattering-matrix prediction for the implemented coherent state.

To assess the signal-level consequence of this experimentally realized output selectivity, the communication-quality evaluation defined in Section II-F is applied using the measured complex output responses at $\tilde{f}$ under the receiver-noise power of –25 dBm. As shown in Fig. 10, the image recovered through port 2 remains visually indistinguishable from the original, whereas the image obtained through port 4 is severely corrupted. The corresponding constellation diagrams in Fig. 11 further reveal a pronounced disparity in signal quality. Port 2 exhibits tightly clustered constellation points with an EVM of 1.265%, together with zero BER and SER for the transmitted data sequence. In contrast, the strongly suppressed port 4 exhibits substantial constellation spreading, with an EVM of approximately 67% and correspondingly large BER and SER, as summarized in Table I. These results demonstrate that the prescribed one-port-dominant allocation produces not only a large output-power contrast but also a pronounced difference in the recoverability of the modulated signal at the two output ports.

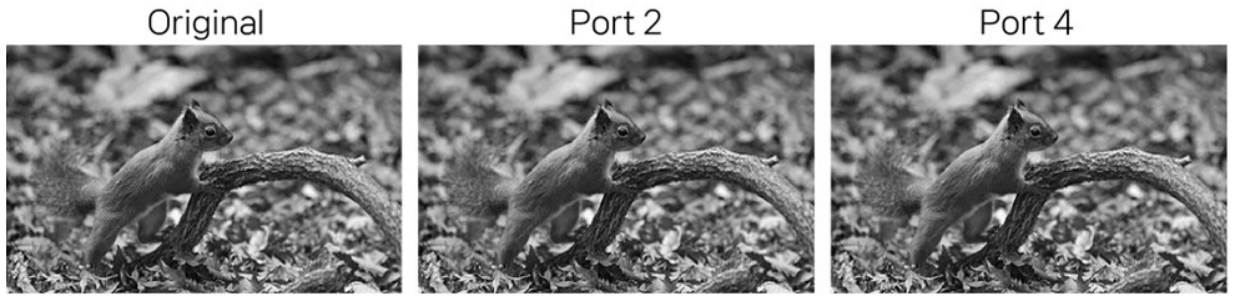

Fig. 15. Original grayscale image and reconstructed images numerically evaluated using the measured output-channel responses at ports 2 and 4 under the equal-power allocation scenario.

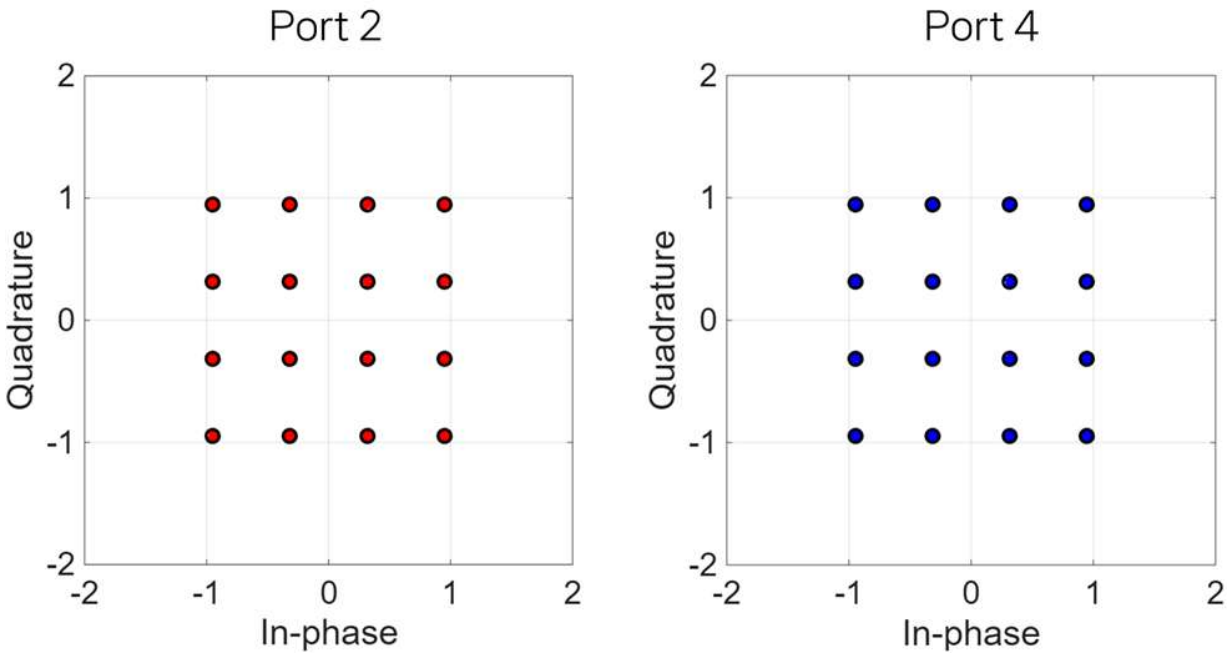

Fig. 16. Equalized 16-QAM constellations numerically evaluated using the measured output-channel responses at ports 2 and 4 under the equal-power allocation scenario.

## *B. Equal-Power Allocation Scenario*

The second experimental case considers the symmetric target $\mathbf{q} = [0.5,0.5]^T$, for which the delivered output power is intended to be shared equally between ports 2 and 4. Applying the same optimization procedure to its measured scattering matrix identifies $\tilde{f} = 5.37325$ GHz, together with the coherent-input parameters $\tilde{\theta} = 46.2^{\circ}$, $\tilde{\phi} = 170.27^{\circ}$. The corresponding normalized coherent input state yields an amplitude ratio of 1.0428 with a cavity-plane input power of 15 dBm. This excitation is reproduced experimentally at ports 1 and 3, and the resulting responses are compared with the scattering-matrix predictions for the same configuration and input state.

Fig. 12 shows the input-side reflected fraction obtained under the optimized coherent state. The calculated and directly measured spectra closely overlap around the selected operating frequency. At the selected operating frequency, the calculated and measured reflected fractions are 0.00706 and 0.00724, corresponding to approximately – 21.5 and –21.4 dB, respectively. Both values are below the reflection threshold specified in Section II-D, showing that the balanced allocation is obtained while maintaining suppressed scattering back into the driven ports.

TABLE I
BER, SER, AND EVM FOR SCENARIOS A AND B

| | One-Port-Dominant Allocation ($\mathbf{q}=[1,0]^T$) | | Equal-Power Allocation ($\mathbf{q}=[0.5,0.5]^T$) | |
|---|---|---|---|---|
| | Port 2 | Port 4 | Port 2 | Port 4 |
| BER | 0 | 0.21 | 0 | 0 |
| SER | 0 | 0.614 | 0 | 0 |
| EVM | 1.265% | 67.196% | 1.768% | 1.778% |

The corresponding output-power fractions are shown in Fig. 13. At the optimized frequency, the calculated allocation is $F_2 = 0.4859$, $F_4 = 0.5141$, whereas the measured fractions are $F_2 = 0.5045$, $F_4 = 0.4955$. The experimentally obtained distribution therefore remains very close to the prescribed 0.5: 0.5 target. The measured spectral responses also follow their calculated counterparts near the selected operating frequency. Together with Fig. 12, these results demonstrate simultaneous satisfaction of the reflection and fractional-allocation requirements for the implemented operating state.

Fig. 14 compares the corresponding absolute output powers. At the selected operating frequency, the calculated powers delivered to ports 2 and 4 are 10.219 and 10.464 dBm, respectively, while the measured values are 10.077 and 10.00 dBm. The measured output powers therefore differ by only approximately 0.08 dB. This confirms that the fractional allocation in Fig. 13 corresponds to nearly equal absolute signal levels at the two output ports. The agreement between the measured and calculated spectra further supports the predicted balanced-delivery response.

The communication consequence of this allocation is examined using the same numerical 16-QAM evaluation and the same imposed receiver-noise power of −25 dBm as in the one-port-dominant case. As shown in Fig. 15, the images reconstructed through both measured output channels remain visually indistinguishable from the original. For this imposed noise level, the measured output powers correspond to SNRs of 35.08 and 35.00 dB at ports 2 and 4, respectively. No bit or symbol errors are observed for either channel over the evaluated sequence. The corresponding constellations are shown in Fig. 16. Both channels exhibit tightly clustered points around the ideal symbol locations. The EVMs obtained using the measured output responses are 1.768% at port 2 and 1.778% at port 4, as summarized in Table I. These results show that the measured equal-power allocation leads to comparable signal recoverability at the two outputs under the common noise assumption.

The two experimental cases demonstrate prescribed selective delivery and balanced power sharing at scenario-specific cavity configurations and selected operating frequencies. Section V examines the complementary condition in which the operating frequency is prescribed. In that condition, frequency is removed from the search variables, and different target allocations are sought at a common frequency through cavity-configuration and coherent-input selection within the same reflection-constrained framework.

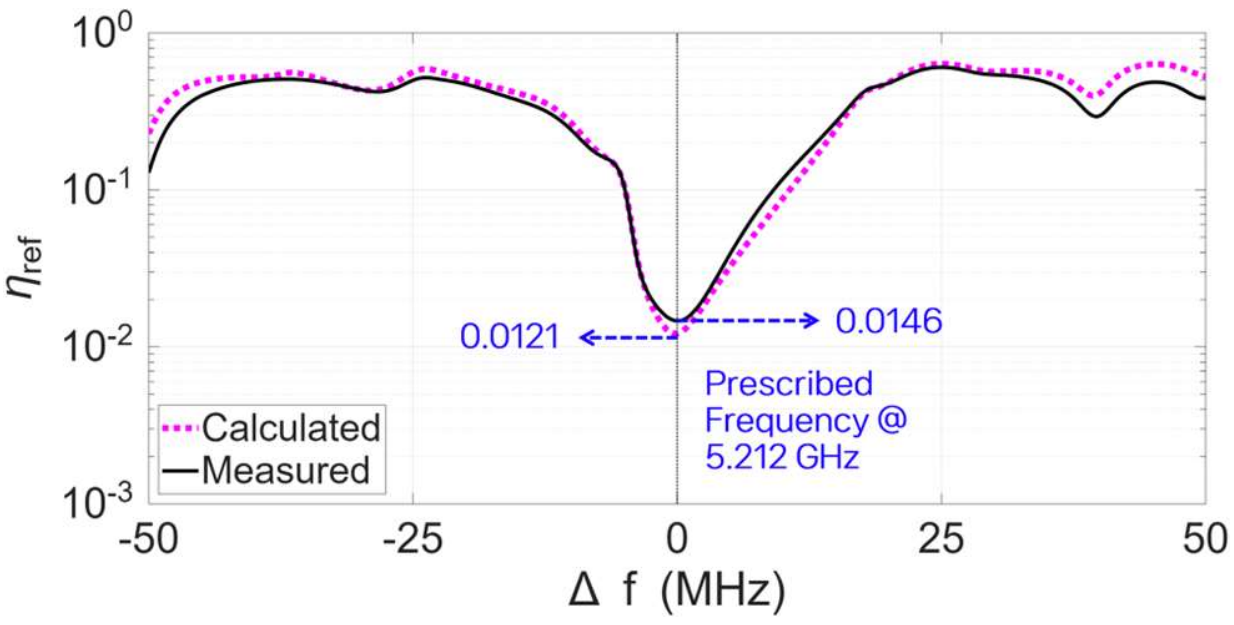

Fig. 17. Input-side reflected fraction for the target allocations $[0.8,0.2]^T$ at the prescribed frequency 5.212 GHz.

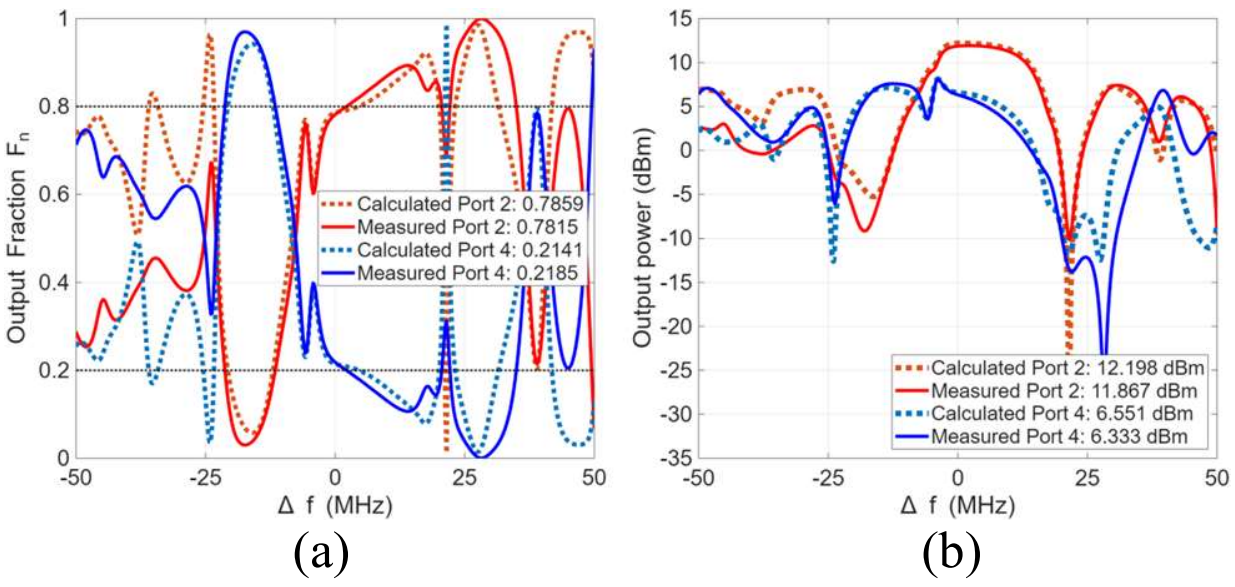

Fig. 18. Calculated and measured output responses for the target allocation $[0.8,0.2]^T$. (a) Fractional output powers. (b) Absolute output powers for a total cavity-plane incident power of 15 dBm.

## V. PRESCRIBED SIGNAL ALLOCATION AT A COMMON OPERATING FREQUENCY

The experiments in Section IV demonstrate representative allocations when the operating frequency can be selected for each scenario. In practical multiport RF systems, however, the carrier may be constrained by channel assignments, receiver tuning, or the available RF passband. Changing the frequency to obtain a different output-power distribution may then require coordinated retuning of the transmitter and receivers. Prescribed-frequency operation addresses this situation by retaining the carrier while adjusting the cavity configuration and coherent input. The relevant question is whether different output-power distributions can be approached at the same operating frequency while maintaining low input-side reflection and useful output delivery.

To examine this condition, two target allocations, $[0.8,0.2]^T$ and $[0.6,0.4]^T$, are evaluated at common prescribed frequency of $f_0 = 5.212$ GHz. The cavity configuration associated with each measurement case is denoted by $\alpha_i$, where the index identifies the configuration associated with the measured scattering matrix $\mathbf{S}(f,\alpha_i)$. For each case, the coherent-input parameters are determined from $\mathbf{S}(f,\alpha_i)$ using the coarse-to-fine search. Frequency is held at $f_0$ throughout both search stages. The search maximizes the calculated output fraction among the considered candidates satisfying the reflection and allocation requirements. The total cavity-plane incident power is 15 dBm.

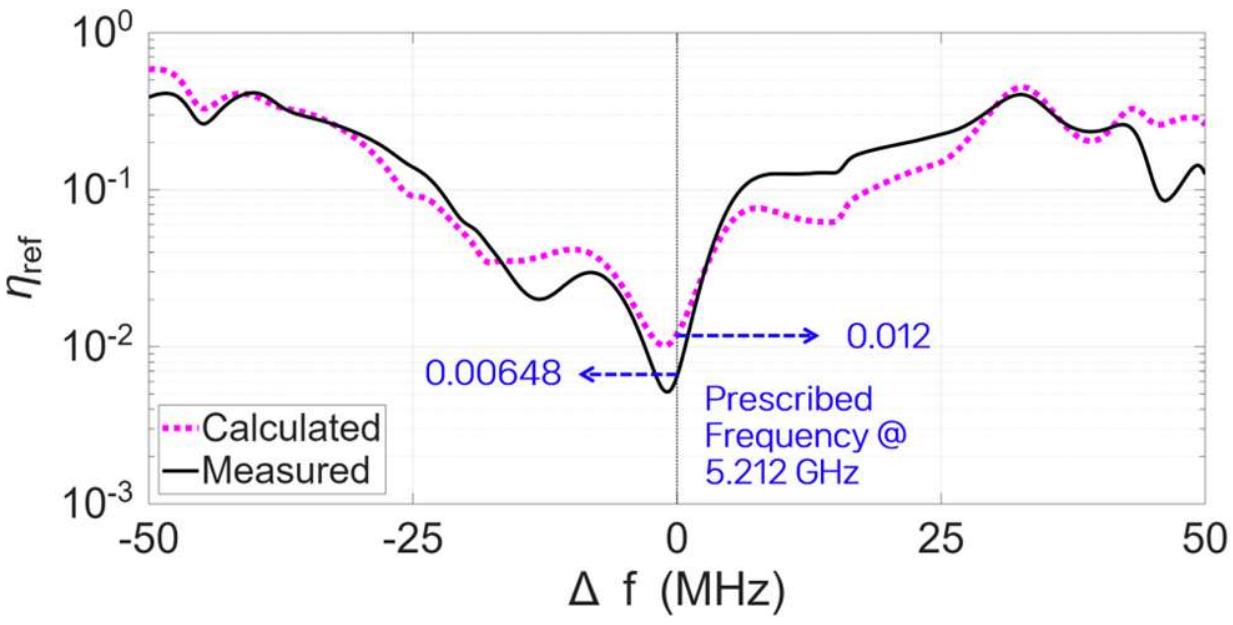

Fig. 19. Input-side reflected fraction for the target allocations $[0.6,0.4]^T$ at the prescribed frequency 5.212 GHz.

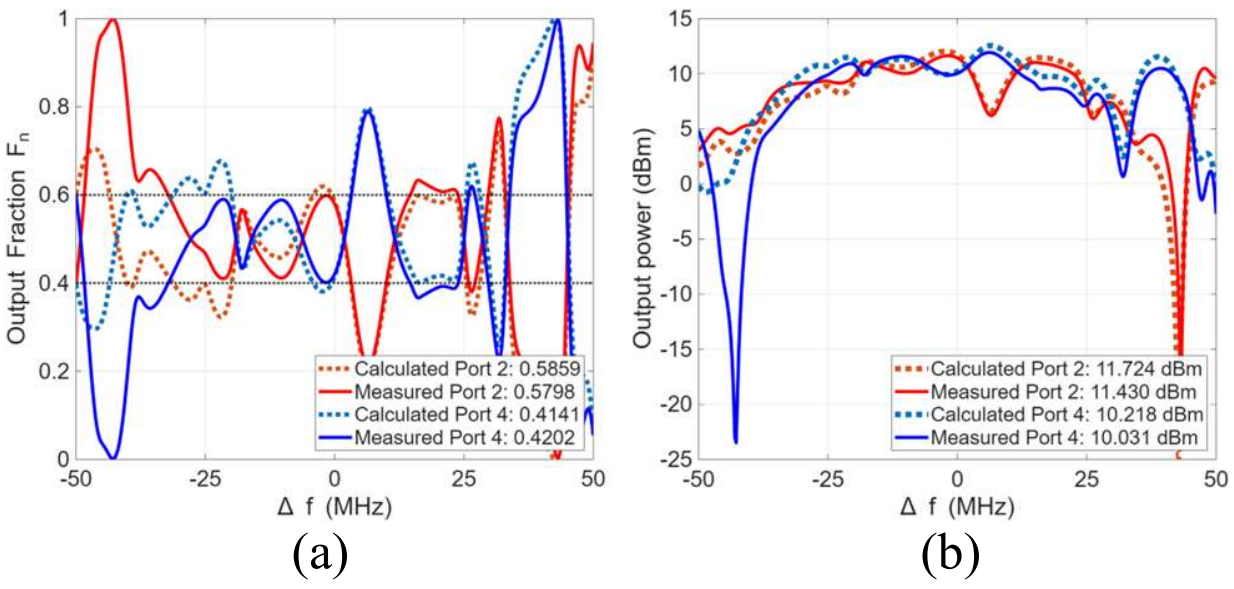

Fig. 20. Calculated and measured output responses for the target allocation $[0.6,0.4]^T$. (a) Fractional output powers. (b) Absolute output powers for a total cavity-plane incident power of 15 dBm.

### *A. Target Allocation of 0.8:0.2*

For $\mathbf{q} = [0.8,0.2]^T$, the selected coherent-input parameters are $\tilde{\theta} = 54.30^\text{o}$ and $\tilde{\phi} = -136^\text{o}$, corresponding to an input amplitude ratio of 1.3916. Fig. 17 compares the calculated and measured input-side reflected fractions. At $f_0$, the calculated fraction is $\eta_{ref} = 0.0121$, whereas the measured fraction is 0.0146, corresponding to approximately –19.15 and -18.35 dB, respectively. Both are below the reflection threshold $\gamma_{\max} \approx 0.0316$ specified in Section II-D. The spectra exhibit a similar reflection-suppression feature near the prescribed frequency.

Fig. 18(a) shows the fractional output-power distribution. At $f_0$, the calculated fractions are $F_2 = 0.7859$ and $F_4 = 0.2141$, with a reported allocation error of approximately 0.0199. The measured fractions are $F_2 = 0.7815$ and $F_4 = 0.2185$. The corresponding absolute powers are shown in Fig. 18(b). At 5.212 GHz, the calculated powers at ports 2 and 4 are 12.198 and 6.551 dBm, while the measured powers are 11.867 and 6.333 dBm, respectively. The calculated and measured total useful output fractions are approximately 0.6674 and 0.6220. Thus, the measurement delivers approximately 62.2% of the incident power to the designated outputs while maintaining the reflected fraction below 1.5%. These quantities distinguish the fractional distribution among the outputs from the total power delivered to them.

### *B. Target Allocation of 0.6:0.4*

The second case considers $\mathbf{q} = [0.6,0.4]^T$ at the same prescribed frequency of 5.212 GHz. The selected coherent-input parameters are $\tilde{\theta} = 34.85^o$ and $\tilde{\phi} = 176.07^o$, yielding amplitude ratio of 0.6963. Fig. 19 compares the input-side reflected fractions. At 5.212 GHz, the calculated and measured values are 0.012005 and 0.00648, corresponding to approximately −19.21 and −21.88 dB, respectively. Both satisfy the reflection requirement. The comparison is made at the prescribed carrier even though the neighboring spectrum contains a reflection minimum slightly displaced from that frequency.

The corresponding output fractions are presented in Fig. 20(a). At $f_0$, the calculated fractions are $F_2 = 0.5859$ and $F_4 = 0.4141$, with a reported allocation error of 0.0199. The measured fractions are $F_2 = 0.5798$ and $F_4 = 0.4202$. Fig. 20(b) compares the absolute output powers. The calculated powers at ports 2 and 4 are 11.724 and 10.218 dBm, whereas the measured values are 11.430 and 10.031 dBm, respectively. The calculated total useful output fraction is 0.8028, and the measured fraction is 0.7580. Approximately 75.8% of the incident power is therefore delivered to the two output ports in the measurement, with an input-side reflected fraction below 0.65%.

Together, these cases demonstrate two distinct measured output-power distributions at a common carrier frequency, with low input-side reflection in both cases. At a fixed frequency and configuration, the relative input amplitude and phase act on a given scattering response; their adjustment alone does not guarantee that an arbitrary target allocation can be reached while satisfying the reflection constraint. Configuration selection provides an additional control by changing the scattering response on which the coherent inputs act. The present experiments employ this additional control and do not establish allocation switching solely through changes in the coherent input state at a fixed cavity configuration.

The scattering-matrix predictions meet the specified design constraints, while the directly measured allocations approximate their respective targets with residual errors above the nominal allocation tolerance. The calculated states lie close to the allocation-feasibility boundary, leaving little margin for differences between the predicted and implemented responses. The results therefore establish representative power redistribution without carrier retuning, while also identifying the remaining allocation-accuracy gap. This capability is relevant when output-power requirements change while the transmitter and receivers must retain their assigned carrier.

## VI. CONCLUSION

This work presented a reflection-constrained coherent-state control framework for prescribed signal allocation in a fixed multiport wave-chaotic environment. By optimizing the relative amplitude and phase of two coherent inputs, the proposed method jointly controls input-side reflection and output-power distribution while maximizing the delivered output power. The framework was validated through full-wave simulation and experimentally demonstrated in a four-port wave-chaotic cavity for both one-port-dominant and equal-power allocation. The measured results closely reproduced the S-matrix-based predictions, demonstrating strong output selectivity in the one-port-dominant case and nearly equal power delivery in the balanced case while maintaining suppressed input-side reflection. A 16-QAM evaluation using the measured complex output responses further showed that the prescribed power distribution translates directly into corresponding differences in signal recoverability. These results demonstrate that coherent input control, combined with selection among available cavity configurations, can provide flexible multiport signal allocation without requiring a massively programmable boundary, offering a general approach for controlled wave transport in complex scattering systems.

## REFERENCES

[1] B. W. Frazier, T. M. Antonsen Jr, S. M. Anlage, and E. Ott, “Wavefront shaping with a tunable metasurface: Creating cold spots and coherent perfect absorption at arbitrary frequencies,” *Phys. Rev. Res*., vol. 2, no. 4, 2020, Art. no. 043422.

[2] P. del Hougne, K. B. Yeo, P. Besnier, and M. Davy, “Coherent wave control in complex media with arbitrary wavefronts,” *Phys. Rev. Lett*., vol. 126, no. 19, May 2021, Art. no. 193903.

[3] H. Cao, A. P. Mosk, and S. Rotter, “Shaping the propagation of light in complex media,” *Nat. Phys.*, vol. 18, pp. 994–1007, Sep. 2022.

[4] M. Horodynski, M. Kühmayer, C. Ferise, S. Rotter, and M. Davy, “Anti-reflection structure for perfect transmission through complex media,” *Nature*, vol. 607, pp. 281–286, Jul. 2022.

[5] J. Erb, N. Shaibe, T. Kottos, and S. M. Anlage, “Robust wave splitters based on scattering singularities in complex non-Hermitian systems,” *Appl. Phys. Lett.*, vol. 128, Art. no. 071105, Feb. 2026.

[6] Q. Xu, C. Jiang, Y. Han, B. Wang, and K. J. R. Liu, “Waveforming: An overview with beamforming,” *IEEE Commun. Surveys Tuts.*, vol. 20, no. 1, pp. 132–149, Firstquarter 2018.

[7] H. S. Park and S. K. Hong, “Investigation of time-reversal based far-field wireless power transfer from antenna array in a complex environment,” *IEEE Access*, vol. 8, pp. 66517–66528, 2020.

[8] A. Roy, Y. Naresh, A. Padmanabhan, A. Chockalingam, and K. J. Vinoy, “Digitally reconfigurable metasurface array for a multipath based wireless link with media-based modulation,” *IEEE Trans. Microw. Theory Techn.*, vol. 70, no. 12, pp. 5418–5426, Dec. 2022.

[9] K. Pichler et al., “Random anti-lasing through coherent perfect absorption in a disordered medium,” *Nature*, vol. 567, pp. 351–355, 2019.

[10] M. F. Imani, D. R. Smith, and P. del Hougne, “Perfect absorption in a disordered medium with programmable meta-atom inclusions,” *Adv. Funct. Mater*., vol. 30, no. 52, Sep. 2020, Art. no. 2005310.

[11] L. Chen, T. Kottos, and S. M. Anlage, “Perfect absorption in complex scattering systems with or without hidden symmetries,” *Nat. Commun.*, vol. 11, no. 1, p. 5826, Nov. 2020.

[12] P. del Hougne, K. B. Yeo, P. Besnier, and M. Davy, “On-demand coherent perfect absorption in complex scattering systems: Time delay divergence and enhanced sensitivity to perturbations,” *Laser Photon. Rev*., vol. 15, no. 7, May 2021, Art. no. 2000471.

[13] B. W. Frazier, T. M. Antonsen, S. M. Anlage, and E. Ott, “Deep-learning estimation of complex reverberant wave fields with a programmable metasurface,” *Phys. Rev. Applied*, vol. 17, p. 024027, Feb 2022.

[14] S. Oh, H. S. Park, and S. K. Hong, “Ultraefficient and port-selective wireless power transfer in complex wave environment via coherent perfect absorption,” *IEEE Trans. Microw. Theory Techn.*, vol. 74, no. 8, pp. 7638–7653, Aug. 2026.

[15] W. R. Sweeney, C. W. Hsu, and A. D. Stone, “Theory of reflectionless scattering modes,” *Phys. Rev. A*, vol. 102, no. 6, Art. no. 063511, Dec. 2020.

[16] C. Ferise, P. del Hougne, S. Félix, V. Pagneux, and M. Davy, “Exceptional points of PT-symmetric reflectionless states in complex scattering systems,” *Phys. Rev. Lett.*, vol. 128, no. 20, Art. no. 203904, May 2022.

[17] A. D. Stone, W. R. Sweeney, C. W. Hsu, K. Wisal, and Z. Wang, “Reflectionless excitation of arbitrary photonic structures: A general theory,” *Nanophotonics*, vol. 10, no. 1, pp. 343–360, 2021.

[18] C. Guo, J. Li, M. Xiao, and S. Fan, “Singular topology of scattering matrices,” *Phys. Rev. B*, vol. 108, no. 15, Art. no. 155418, Oct. 2023.

[19] J. Sol, A. Alhulaymi, A. D. Stone, and P. del Hougne, “Reflectionless programmable signal routers,” *Sci. Adv.*, vol. 9, Art. no. eadf0323, Jan. 2023.

[20] X. Jiang *et al*., “Coherent control of chaotic optical microcavity with reflectionless scattering modes,” *Nat. Phys.*, vol. 20, pp. 109–115, Jan. 2024.

[21] F. T. Faul, L. Cronier, A. Alhulaymi, A. D. Stone, and P. del Hougne, “Agile free-form signal filtering and routing with a chaotic-cavity-backed non-local programmable metasurface,” *Adv. Sci.*, vol. 12, Art. no. 2500796, 2025.

[22] K. Kurokawa, “Power waves and the scattering matrix,” *IEEE Trans. Microw. Theory Techn.*, vol. 13, no. 2, pp. 194–202, Mar. 1965.

[23] J. Tapie and P. del Hougne, “Experimental multiport-network parameter estimation for a dynamic metasurface antenna,” *IEEE Trans. Antennas Propag.*, vol. 74, no. 7, pp. 6102–6117, Jul. 2026.

[24] R. J. Williams, P. Ramírez-Espinosa, J. Yuan, and E. de Carvalho, “Electromagnetic based communication model for dynamic metasurface antennas,” *IEEE Trans. Wireless Commun.*, vol. 21, no. 10, pp. 8616–8630, Oct. 2022.

[25] K. Cho and D. Yoon, “On the general BER expression of one- and two-dimensional amplitude modulations,” *IEEE Trans. Commun.*, vol. 50, no. 7, pp. 1074–1080, Jul. 2002.

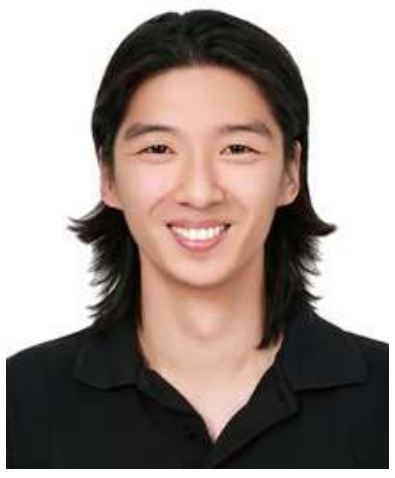

**Sooyoung Oh** (Graduate Student Member, IEEE) received the B.S degree in Electronic Engineering from Soongsil University, Seoul, South Korea, in 2021, where he is currently pursuing the Ph. D. degrees in electronic engineering. His research interests include antennas, nonlinear radar, radar signal processing, mmWaves wireless power transfer, AI-assisted EM analysis and wave in complex environment.

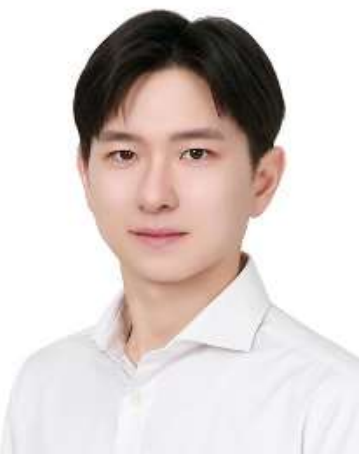

**Sun K. Hong** (Senior Member, IEEE) received the B.S. degree in electrical engineering from the University of Maryland, College Park, MD, USA, in 2005, and the M.S. and Ph.D. degrees in electrical engineering from Virginia Tech, Blacksburg, VA, USA, in 2008 and 2012, respectively. He is currently a Professor in the School of Electronic Engineering at Soongsil University, Seoul, South Korea. From 2005 to 2015, he was a research engineer at the US Naval Research Laboratory, Washington, DC, USA, where he was involved in research related to time-domain techniques in electromagnetics, nonlinear electromagnetic interaction, radars, electromagnetic scattering, high power microwave (HPM) applications and antennas. From 2015 to 2017 he was an Assistant Professor in the Department of Electrical and Computer Engineering at Rose-Hulman Institute of Technology, Terre Haute, IN, USA. Since 2017, he has been with Soongsil University. His current research interests include wavefront control techniques, wireless power transfer, EM waves in complex propagation environment, detection of nonlinear devices, radars and high-power electromagnetics and antennas.